\documentclass{article}
\usepackage{multirow}
\usepackage{amsmath,amssymb,amsfonts}
\usepackage{amsthm}
\usepackage{mathrsfs}
\usepackage[title]{appendix}%
\usepackage{xcolor}%
\definecolor{cPS}{HTML}{E6E6E6}
\definecolor{cMem}{HTML}{D3E5F7}
\definecolor{cCtl}{HTML}{D9EED5}
\definecolor{cCmp}{HTML}{FBDDBA}
\definecolor{cReg}{HTML}{FFF2BF}
\definecolor{cAU}{HTML}{F5B97A}
\definecolor{cPink}{HTML}{F8D0E0}
\usepackage{textcomp}%
\usepackage{manyfoot}%
\usepackage{booktabs}%
\usepackage[ruled,vlined,linesnumbered]{algorithm2e}%
\SetKwInput{KwInput}{Input}
\SetKwInput{KwOutput}{Output}
\usepackage{listings}%
\usepackage{silence}
\usepackage{dsfont}
\usepackage{subcaption}
\usepackage{blochsphere}

\usepackage{tikz}
\usetikzlibrary{positioning,arrows.meta,calc,math,angles,quotes,shapes.geometric,backgrounds}
\usetikzlibrary{quantikz2}
\usepackage{graphicx}
\usepackage[colorlinks=true, citecolor=blue]{hyperref}
\usepackage{comment}
\usepackage{stmaryrd} 
\usepackage{pgfplots}   
\pgfplotsset{compat=1.18}

\usepackage[left = 3cm, right = 2.5cm, top = 3.25cm, bottom = 3.25cm]{geometry}

\author{Suhas N Bharadwaj$^1$, Jeevan R Segu$^2$, Kottu Sai Vasistha$^3$ and Kaustav Bhowmick$^4$\\ 
    \small{$^{1-4}$Department of Electronics and Communication, PES University, Bengaluru, India}\\ 
    \small{Email: \{$^1$suhasn.bharadwaj, $^2$jeevansegu03, $^3$saivasisth\}@gmail.com $^4$kaustavbhowmick@pes.edu}
}

\begin{document}

\title{A Memory-efficient Representation of the Quantum State Vector}
\date{}

\maketitle

\begin{abstract}
This work shows the type of geometric representations that can be used for quantum circuit simulators, and also proposes a quantised state vector to minimise the memory requirements of a quantum circuit simulator, and to develop an FPGA-based hardware accelerator. The proposed approach utilises non-linear quantisation which reduces the memory requirements by $8\times$ when using 8 bits for quantisation, compared against a state vector using double precision floating point numbers. The developed hardware accelerator achieves a reduction in the number of cycles of $76\text{--}87\times$, or a $5.7\times$ wall-clock speedup at $50\text{ MHz}$ vs.\ $667\text{ MHz}$ for $10$ qubits, when performing a QFT over the same representation in software. It remains slower than optimised software simulators running on a desktop CPU, e.g., by $7\text{--}25\times$ for the QFT at $10$ qubits. Its magnitude estimator also inflates the state norm as the number of gates requiring conversion grows, so the $b=8$ hardware results are exact for permutation and phase gates but degrade with depth for superposition and rotation gates.
\end{abstract}

\section{Introduction}
% Quantum computers have long been heralded as the next step in large scale computing, largely owing to their parallel processing capabilities. Algorithms designed to run on quantum computers such as Bernstein-Vazirani \cite{Vazerani1997}, Deutsch-Jozsa \cite{Deutsch1992}, Quantum Fourier Transform (QFT) \cite{NielsenAndChuang}, etc, all have lower time complexities than their classical counterparts, owing to parallel computation. Quantum bits, or qubits for short, are realised in several ways such as transmons, quantum dots, trapped ions, photons, among others, and just like classical bits, are realised through two level systems. The behaviour of qubits is governed by quantum mechanics, which allows them to be in superposition \cite{NielsenAndChuang}, enabling the aforementioned parallel computing capabilities.

While quantum algorithms theoretically offer significant computational advantages, a gap exists between the requirements of advanced algorithms and the hardware capabilities of today's Noisy Intermediate-Scale Quantum (NISQ) devices. Scaling physical qubits and their associated control circuits is hindered by their sensitivity to noise, increasing development effort and time. Consequently, classical simulators have become indispensable tools for algorithm verification and system development. These simulators represent an $n$-qubit system using a state vector in the Hilbert space $\mathds{C}^{2^n}$, utilising unitary matrices to represent quantum gates. Simulators modelling the effects of noise employ density matrices, though the foundational operating principles remain the same.

% There is a difference between the capabilities of the quantum computer of today and the requirements of the latest algorithms, such as variational algorithms, as the number of qubits and control circuits have not kept up with the development of algorithms. Quantum computers are highly sensitive to noise, which increases their development effort and time. Simulators have been developed to fill in the gap, which can simulate the qubits behaviourally. These simulators represent an $n$-qubit system using a state vector in the Hilbert space $\mathds{C}^{2^n}$, with unitary matrices representing the quantum gates. Simulators aiming to show the effects of noise use density matrices but the operating principle remains the same. 

Several works have been published using FPGAs to accelerate these simulations \cite{Moawad2022, Khalid2021, Lee2016}, with the primary reason being to parallelise the workload. However, they have limited on-chip memory compared to traditional computers, limiting the number of qubits that can be simulated. To address these memory limitations, a quantised version of one axis of the Bloch sphere was proposed by Hlukhov \cite{Hlukhov2020}, but it does not allow for a general representation and simulation as the other axis is lacking. Hawargi and Akshay \cite{Hawargi2023} improved upon it by similarly quantising the other axis and encoding data into the qubits.

The quantised Bloch sphere approach, however, is disadvantageous as it cannot be used to represent entangled states, contrary to the suggestions of \cite{Hawargi2023}, because two independent Bloch spheres cannot be used to represent two entangled qubits. This work explains why this is so, even for more complex geometric representations based on Cayley-Dickson constructions, before presenting an alternative solution which involves representing the complex elements of the state vector in their quantised polar forms instead of cartesian forms, doing away with floating point representations, thereby providing an overall reduction in memory requirements. The quantisation procedure is non-linear, which allows for representation of the qubits' states more accurately than a linear approach and simplifies native phase and permutation gates, while incurring conversion overhead only for superposition and rotation gates. Further, this work proposes algorithms to apply quantum gates while using the proposed non-linear quantisation to reduce conversions to cartesian fixed-point representations.

This paper is divided into 6 sections. Following this introduction, Section \ref{sec:geometry_of_entangled_qubits} explains reasons why Bloch spheres cannot be used to represent an entangled quantum state, which is followed by Section \ref{sec:quantised_state_vector}, where the proposed quantisation procedure has been explained. Section \ref{sec:hw_accelerator} explains the design of the HW accelerator, and its performance results have been captured in Section \ref{sec:results}. Section \ref{sec:conclusion} concludes this work.

\section{On the Geometric Representation of Entangled Qubits}
\label{sec:geometry_of_entangled_qubits}

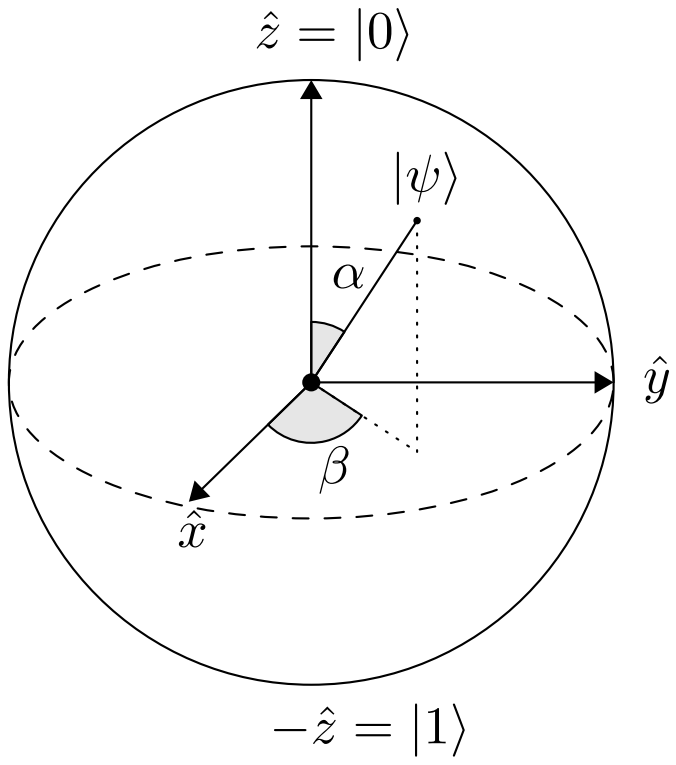
\begin{figure}
    \centering
    \begin{tikzpicture}[line cap=round, line join=round, >=Triangle]
        \clip(-2.19,-2.49) rectangle (2.66,2.58);
        \draw [shift={(0,0)}, fill, fill opacity=0.1] (0,0) -- (56.7:0.4) arc (56.7:90.:0.4) -- cycle;
        \draw [shift={(0,0)}, fill, fill opacity=0.1] (0,0) -- (-135.7:0.4) arc (-135.7:-33.2:0.4) -- cycle;
        \draw(0,0) circle (2cm);
        \draw [rotate around={0.:(0.,0.)},dash pattern=on 3pt off 3pt] (0,0) ellipse (2cm and 0.9cm);
        \draw (0,0)-- (0.70,1.07);
        \draw [->] (0,0) -- (0,2);
        \draw [->] (0,0) -- (-0.81,-0.79);
        \draw [->] (0,0) -- (2,0);
        \draw [dotted] (0.70,1.07)-- (0.7,-0.46);
        \draw [dotted] (0,0)-- (0.7,-0.46);
        \draw (-0.08,-0.3) node[anchor=north west] {$\beta$};
        \draw (0.01,0.9) node[anchor=north west] {$\alpha$};
        \draw (-1.01,-0.72) node[anchor=north west] {$\hat{x}$};
        \draw (2.07,0.3) node[anchor=north west] {$\hat{y}$};
        \draw (-0.5,2.6) node[anchor=north west] {$\hat{z}=\ket{0}$};
        \draw (-0.4,-2) node[anchor=north west] {$-\hat{z}=\ket{1}$};
        \draw (0.4,1.65) node[anchor=north west] {$\ket{\psi}$};
        \scriptsize
        \draw [fill] (0,0) circle (1.5pt);
        \draw [fill] (0.70,1.07) circle (0.5pt);
    \end{tikzpicture}   
    \caption{A Bloch sphere in which the state is described by Equation \ref{eqn:bloch_vector}. Note: While $\theta$ and $\phi$ are commonly used to represent the polar and azimuthal angles, respectively, $\alpha$ and $\beta$ have been used to avoid confusion with notations used in subsequent sections.}
    \label{fig:bloch_vector}
\end{figure}

Individual qubits are typically represented geometrically through a Bloch sphere, which is illustrated in Figure \ref{fig:bloch_vector}. All single qubit states can be mapped on the Bloch sphere. There are three orthogonal axes along which $\ket{0}$ and $\ket{1}$ are mapped onto the $z$-axis, while $\ket{+}$ and $\ket{-}$ are mapped onto the $x$-axis, and $\ket{+i}$ and $\ket{-i}$ are mapped onto the $y$-axis. The Bloch sphere has two degrees of freedom, given by the polar and azimuthal angles, $\alpha$ and $\beta$. The radius of the sphere is always unity, arising from the constraint that probabilities must always sum up to unity. A state $\ket{\psi}$ can be mapped onto the Bloch sphere using Equation \ref{eqn:bloch_vector}, where $i = \sqrt{-1}$.

\begin{equation}
    \label{eqn:bloch_vector}
    \ket{\psi} = \cos\left(\frac{\alpha}{2}\right) \ket{0} + e^{i\beta} \sin\left(\frac{\alpha}{2}\right) \ket{1}
\end{equation}

Hlukhov \cite{Hlukhov2020, Hlukhov2020-2} quantised the polar axis of the Bloch sphere and omitted the azimuthal axis, considering only the real values of qubits, meaning that the phase of the qubits was not considered. This prevents the simulation of algorithms such as QFT which rely on the phase of the qubits. Hawargi and Akshay \cite{Hawargi2023} added the phase, and aimed to simulate entangled states and quantum communication using basis encoding \cite{Weigold2022}. However, their work considers collapsing a qubit which is in superposition to apply the CNOT gate as their implementation was completely deterministic. 

Further, Bloch spheres cannot be used to represent qubits in entanglement. This is because mathematically, entangled states contain more dimensions, which independent Bloch spheres cannot represent, e.g., two entangled qubits represented with two independent Bloch spheres have four total degrees of freedom between them, excluding global phase, whereas an entangled two-qubit state requires six degrees of freedom up to global phase, or seven on the unit sphere $S^7$. Mosseri and Dandoloff \cite{Mosseri2001}, and Bernevig and Chen \cite{Bernevig2003} show that quaternions and octonions naturally parametrise two- and three-qubit states, respectively, by identifying the normalised state space of an $n$-qubit system with the unit sphere $S^{2^{n+1}-1}$ within the Hilbert space $\mathds{C}^{2^n}$, where $S^m = \{x \in \mathds{R}^{m+1}:\|x\| = 1\}$. Applying the Hopf fibration $S^{2^{n+1}-1} \to S^{2^n}$, whose base space can be visualised via stereographic projection, yields a map that is entanglement sensitive, where separable states project onto a restricted subset of the base space, while entangled states occupy its full dimensionality. However, by Hurwitz's theorem, there are only four normed division algebras, and the Hopf fibrations exist only for $S^1, S^3, S^7$ and $S^{15}$, making the geometric representation fundamentally tied to systems of at most three qubits \cite{Conway2003}.

\section{Quantising the State Vector}
\label{sec:quantised_state_vector}
As mentioned earlier, the state vector $\ket{\psi}$ of an $n$-qubit system belongs to the Hilbert space $\mathds{C}^{2^n}$, meaning that each element in it is complex-valued. To represent the state using a digital system, floating point representations are typically used. Simulators such as Qiskit, Cirq or Intel-QS \cite{Qiskit2019, Cirq2021, Guerreschi2020} use double precision floats, which require 64 bits. For a complex number, this means that 128 bits are used. Since the state vector contains $2^n$ dimensions, the total number of bits required becomes $2^n \times 128$, which limits the scalability on systems with a limited amount of memory.

Hawargi and Akshay \cite{Hawargi2023} quantised the Bloch sphere using 5 bits per angle, which requires $10n$ bits, but with the limitation that the qubits remain separable. To improve upon this, each element within the state vector can be quantised instead. Each element $\psi_k = a_k + ib_k$, where $a_k, b_k \in [-1, 1]$, $a_k^2 + b_k^2 \le 1$, and $k \in \{0, \ldots, 2^n - 1\}$, can be quantised linearly with step size $2^{1-b}$, e.g., $7.81 \times 10^{-3}$ for $b=8$, but this may lead to lower fidelity during simulations as the step sizes may end up being large when fewer bits for quantisation are used.

This can be remedied by instead representing the elements in polar form, and quantising the phase $\phi$ which is parametrised through the angle $\varphi$, and radius $r$ which is parametrised through the angle $\theta$, as dyadic fractions of $\pi$, which allows phase rotations in algorithms such as QFT to remain exact up to $k \le b$, leaving only radial amplitude quantisation error. Equations \ref{eqn:theta} and \ref{eqn:varphi} describe how the quantised parameters relate to their polar counterparts. The step sizes with this approach are $\pi/2^{b}$ for $\theta$ and $\pi/2^{b-1}$ for $\phi$, where $b$ is the number of bits used for quantisation per axis. The total amount of bits required for an $n$-qubit system with this representation requires $2^n \times 2b$ bits, reducing the total amount of bits from using double precision floating point numbers by a factor of $128/(2b)$, by trading accuracy for memory, which is useful for a hardware (HW) accelerator.

\begin{table}
    \centering
    \caption{Worst-case radial and phase step sizes, $\Delta r$ and $\Delta\phi$, with the proposed approach and comparison against floating-point machine epsilon, i.e., $\Delta_{\text{float}} = 2^{-M}$ on $[1,2)$. Smaller step size is better; note that floating-point step sizes shrink near zero whereas $\Delta r$ increases near zero. $b = 5$ has been added to compare against \cite{Hawargi2023}.}
    \label{tab:step_sizes}
    \begin{tabular}{*{5}{c}}
        \hline
        $b$& $2b$& $\Delta r$& $\Delta \phi$& $\Delta_{\text{float}}$\\ \hline \hline
        5  & 10  & $9.8175 \times 10^{-2}$  & $1.9635 \times 10^{-1}$  & -- \\ \hline
        8  & 16  & $1.2272 \times 10^{-2}$  & $2.4544 \times 10^{-2}$  & $1.2500 \times 10^{-1}$ (fp8 - E4M3 \cite{Micikevicius2022})\\ \hline
        16 & 32  & $4.7937 \times 10^{-5}$  & $9.5874 \times 10^{-5}$  & $9.7656 \times 10^{-4}$ (fp16)\\ \hline
        32 & 64  & $7.3146 \times 10^{-10}$ & $1.4629 \times 10^{-9}$  & $1.1921 \times 10^{-7}$ (fp32)\\ \hline
        64 & 128 & $1.7031 \times 10^{-19}$ & $3.4061 \times 10^{-19}$ & $2.2204 \times 10^{-16}$ (fp64)\\ \hline
    \end{tabular}
\end{table}

\begin{equation}
    \label{eqn:theta}
    r_k = \cos\left(\frac{\pi}{2^b}\theta_k\right)
    \qquad \theta_k \in \{0,1,\ldots,2^{b-1}\},
\end{equation}

Since $r_k \in [0, 1]$, only $2^{b-1}+1$ of the $2^b$ codes are used for $\theta_k$, with $\theta_k = 2^{b-1}$ representing $r_k = 0$, leaving the upper half of the code space unused.

\begin{equation}
    \label{eqn:varphi}
    \phi_k = \frac{\pi}{2^{b-1}}\varphi_k,
    \qquad \varphi_k \in \{0,1,\ldots,2^b-1\}
\end{equation}

\subsection{Non-Uniform Radial Quantisation and Underflow Threshold}
The polar representation described by Equation \ref{eqn:theta} produces varying step sizes as opposed to standard polar representations or cartesian representations. The step size is given by Equation \ref{eqn:theta_step_size}, and can be further approximated when $2^b \gg 1$ as described by Equation \ref{eqn:theta_step_size_approx}.

\begin{equation}
    \label{eqn:theta_step_size}
    \Delta r(\theta) = |r(\theta + 1) - r(\theta)| = \left| \cos\left(\frac{\pi (\theta+1)}{2^b}\right) - \cos\left(\frac{\pi \theta}{2^b}\right) \right|% \approx \frac{\pi}{2^b} \sin\left(\frac{\pi\theta}{2^b}\right)
\end{equation}

\begin{equation}
    \label{eqn:theta_step_size_approx}
    \Delta r(\theta) = 2\sin\left(\frac{\pi(2\theta + 1)}{2^{b+1}}\right)\sin\left(\frac{\pi}{2^{b+1}}\right) \approx \frac{\pi}{2^b} \sin\left(\frac{\pi\theta}{2^b}\right)
\end{equation}

% The resolution is finest near $r=1$, i.e., as $\theta \rightarrow 0$, where the error is given by $|\cos(\pi/2^b) - 1|$ which translates to $7.522 \times 10^{-5}$ for $b=8$. The step size becomes the most course near $r=0$, at $1.23 \times 10^{-2}$ for $b=8$. This bears an effect on norm preservation, which in turn affects the fidelity.

% When the amplitude of an element within the state vector is on the same order of magnitude as the maximum radial step size, it is prone to suffering from amplitude underflow. If all qubits are in equal superposition, i.e., each element has an amplitude of $2^{-n/2}$, then the number of qubits at which underflow occurs for a given number of quantisation bits $b$ is given by Equation \ref{eqn:underflow}

The resolution is finest near $r=1$, i.e., as $\theta \rightarrow 0$, where the step size is given by $|\cos(\pi/2^b) - 1|$ which translates to $7.53 \times 10^{-5}$ for $b=8$. The step size becomes the coarsest near $r=0$, i.e., as $\theta \to 2^{b-1}$, peaking at $\sin(\pi/2^b) \approx \pi/2^b \approx 1.23 \times 10^{-2}$ for $b=8$. This bears an effect on norm preservation, which in turn affects the fidelity.

When the amplitude of an element within the state vector is on the same order of magnitude as the maximum radial step size, it is prone to suffering from amplitude underflow. For an $n$-qubit equal superposition state where each amplitude is $2^{-n/2}$, underflow occurs when the amplitude falls below the coarsest resolution, $2^{-n/2} \le \pi / 2^b$, and is described by Equation \ref{eqn:underflow}.

\begin{equation}
    \label{eqn:underflow}
    n \ge 2\left(b - \log_2 \pi\right) \approx 2(b - 1.65)
\end{equation}

For $b = 8$, this gives $n \ge 12.7$, indicating that equal-superposition amplitudes fall below a single radial LSB at $n \ge 13$ qubits, collapsing to zero below $\Delta r_{\max}/2$ at $n \ge 15$ under round-to-nearest, or saturating upward to $\cos(127\pi/256) \approx 0.0123$ under floor truncation.

\section{Accelerator Design}
\label{sec:hw_accelerator}
\subsection{Memory Allocation}
The quantised state vector comprising $\theta$ and $\varphi$ is stored in a block random access memory (BRAM), with 32-bits per word, where each byte is used to store values of $\theta$ and $\varphi$, i.e., $b=8$, for word index $w \in \{0, 1, ..., 2^{n-1}-1\}$ as shown in Equation \ref{eqn:bram_packing}.

\begin{equation}
    \label{eqn:bram_packing}
    \text{word}[w] = \underbrace{\theta_{2w+1}}_{\text{[31:24]}}
                \;\Big|\; \underbrace{\varphi_{2w+1}}_{\text{[23:16]}}
                \;\Big|\; \underbrace{\theta_{2w}}_{\text{[15:8]}}
                \;\Big|\; \underbrace{\varphi_{2w}}_{\text{[7:0]}}.
\end{equation}

A Xilinx Zynq-7000 SoC \cite{zynq7000} has been used for the implementation, which provides access to dual-port BRAM, through which two words can be read at once, allowing for acceleration via parallelism. At $b = 8$, one BRAM of 36\,Kb, consisting of $1024 \times 32$-bit words, can accommodate $2048$ amplitudes, i.e., 11 qubits, while the benchmarked RTL configuration supports up to 10 qubits, which is also the largest size tested. The state is initialised to $\ket{00...0}$ by setting $\theta_0$ to 0 and setting the remaining $\theta$ elements to $128$, with all elements of $\varphi$ left at zero, as shown in Equation \ref{eqn:init_state}.

\begin{equation}
    \label{eqn:init_state}
    \begin{aligned}
        \text{word}[0] &= \texttt{0x80000000}\ (\theta_1 = 128, \varphi_1 = 0\ |\ \theta_0 = 0, \varphi_0 = 0) \\
        \text{word}[w>0] &= \texttt{0x80008000}\ (\theta_{2w+1} = 128, \varphi_{2w+1} = 0\ |\ \theta_{2w} = 128, \varphi_{2w} = 0)
    \end{aligned}
\end{equation}

\subsection{Overview of the Setup}
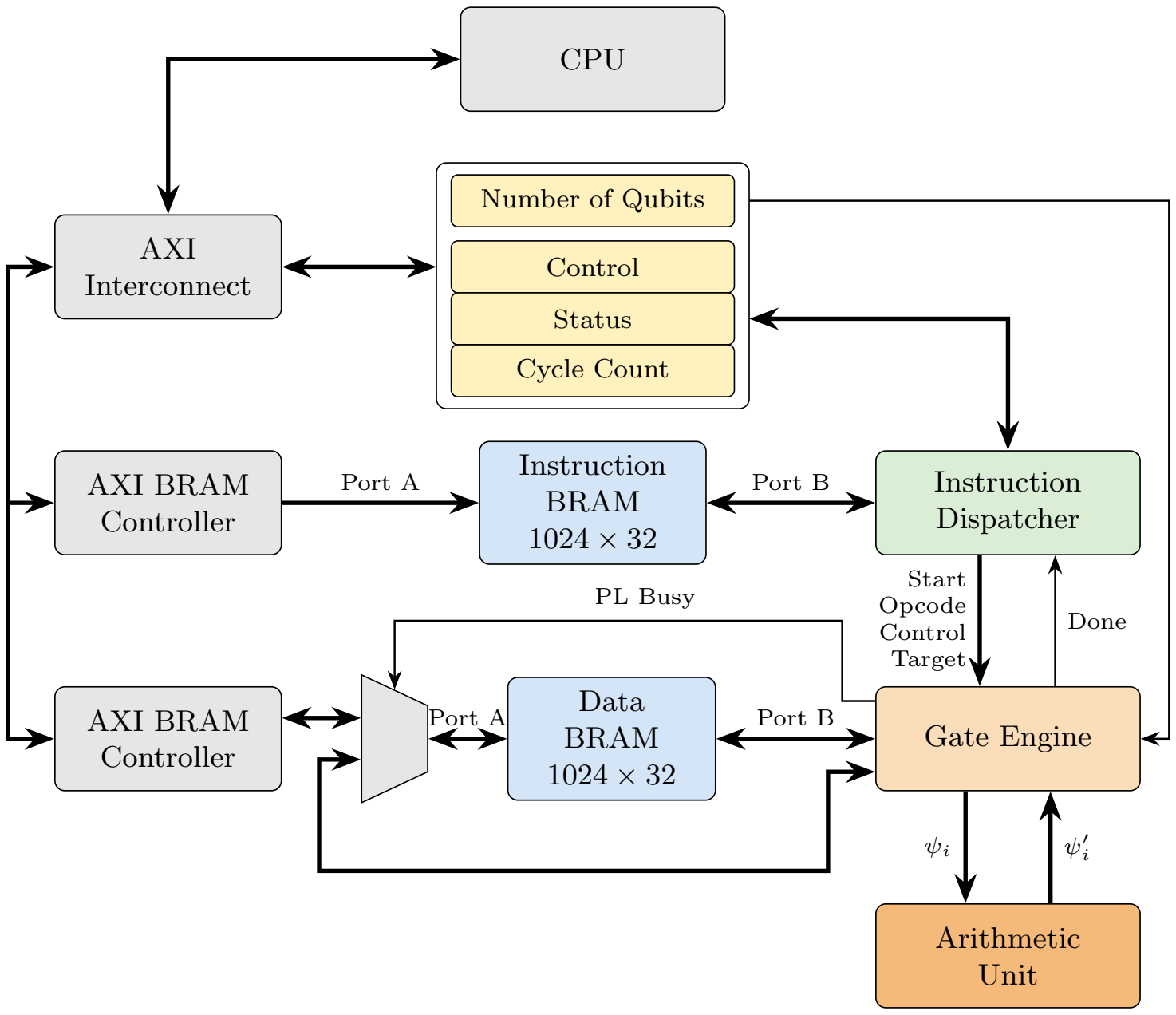
\begin{figure}[!t]
    \centering
    \resizebox{0.6\textwidth}{!}{%
    \begin{tikzpicture}[
        >=Stealth,
        font=\small,
        proc/.style={rectangle, rounded corners=3pt, draw, align=center, minimum height=11mm, minimum width=24mm, inner sep=4pt},
        reg/.style={rectangle, rounded corners=2pt, draw, align=center, minimum height=5.5mm, minimum width=30mm, inner sep=2pt, font=\footnotesize},
        mux/.style={trapezium, trapezium left angle=65, trapezium right angle=65, shape border rotate=270, draw, minimum width=1mm, minimum height=7mm, inner sep=0.1pt},
        bus/.style={<->, line width=1.3pt},
        bus1/.style={->, line width=1.3pt},
        wire/.style={->, line width=0.6pt},
    ]
        % Top CPU
        \node[proc, fill=cPS, minimum width=28mm] (cpu) at (5.6, 9.1) {CPU};

        % AXI Interconnect & Shared Registers
        \node[proc, fill=cPS] (axi) at (1.1, 6.9) {AXI\\Interconnect};
        \node[reg, fill=cReg] (nq)   at (5.6, 7.60) {Number of Qubits};
        \node[reg, fill=cReg] (ctrl) at (5.6, 6.90) {Control};
        \node[reg, fill=cReg] (stat) at (5.6, 6.35) {Status};
        \node[reg, fill=cReg] (cyc)  at (5.6, 5.80) {Cycle Count};
        \draw[rounded corners=3pt] ($(nq.north west)+(-1.5mm,1.2mm)$) rectangle ($(cyc.south east)+(1.5mm,-1.2mm)$);

        % Instruction path
        \node[proc, fill=cPS] (axib_i) at (1.1, 4.4) {AXI BRAM\\Controller};
        \node[proc, fill=cMem] (ibram)  at (5.6, 4.4) {Instruction\\BRAM\\$1024 \times 32$};
        \node[proc, fill=cCtl, minimum width=28mm] (disp) at (10, 4.4) {Instruction\\Dispatcher};

        % Data path
        \node[proc, fill=cPS] (axib_d) at (1.1, 1.9) {AXI BRAM\\Controller};
        \node[mux, fill=cPS]  (mux)    at (3.5, 1.9) {};
        \node[proc, fill=cMem, minimum width=22mm] (dbram)  at (5.8, 1.9) {Data\\BRAM\\$1024 \times 32$};
        \node[proc, fill=cCmp, minimum width=28mm] (engine) at (10, 1.9) {Gate Engine};

        % Arithmetic Unit
        \node[proc, fill=cAU, minimum width=28mm] (au) at (10, -0.4) {Arithmetic\\Unit};

        % CPU <-> AXI Interconnect
        \draw[bus] (cpu.west) -| (axi.north);

        % AXI Interconnect branches (bus)
        \draw[bus] (axi.east) -- ($(ctrl.west)+(-1.5mm,0)$ |- axi.east);
        \coordinate (trunk) at (-0.6, 6.9);
        \draw[bus]  (axi.west) -- (trunk) |- (axib_d.west);
        \draw[bus1] (trunk |- axib_i.west) -- (axib_i.west);

        % Registers <-> Instruction Dispatcher
        \draw[bus] ($(stat.east)+(1.5mm,0)$) -| (disp.north);

        % Number of Qubits -> Gate Engine (thin wire)
        \draw[wire] ($(nq.east)+(1.5mm,0)$) -- ++(4.45,0) |- (engine.east);

        % Instruction BRAM connections
        \draw[bus1] (axib_i.east) -- node[above, font=\scriptsize] {Port A} (ibram.west);
        \draw[bus]  (ibram.east)  -- node[above, font=\scriptsize] {Port B} (disp.west);

        % Data BRAM & MUX connections
        \draw[bus] ($(axib_d.east)+(0,0.22)$) -- ($(mux.west)+(0,0.22)$);
        \draw[bus] (mux.east)   -- node[above, font=\scriptsize] {Port A} (dbram.west);
        \draw[bus] (dbram.east) -- node[above, font=\scriptsize] {Port B} (engine.west);

        % Gate Engine -> MUX (Port A feedback bus)
        \draw[bus] ($(engine.west)+(0,-0.35)$) -- ++(-0.5,0) |- (2.7, 0.5) |- ($(mux.west)+(0,-0.22)$);

        % PL Busy wire (Gate Engine -> MUX)
        \draw[wire] ($(engine.west)+(0,0.4)$) -- ++(-0.35,0) |- node[pos=0.72, above, font=\scriptsize] {PL Busy} (3.5, 3.15) -- (mux.north);

        % Dispatcher <-> Gate Engine
        \draw[bus1] ($(disp.south)+(-0.3,0)$) -- node[left, align=right, font=\scriptsize] {Start\\Opcode\\Control\\Target} ($(engine.north)+(-0.3,0)$);
        \draw[wire] ($(engine.north)+(0.5,0)$) -- node[right, font=\scriptsize] {Done} ($(disp.south)+(0.5,0)$);

        % Gate Engine <-> Arithmetic Unit
        \draw[bus1] ($(engine.south)+(-0.45,0)$) -- node[left, font=\scriptsize] {$\psi_i$} ($(au.north)+(-0.45,0)$);
        \draw[bus1] ($(au.north)+(0.45,0)$) -- node[right, font=\scriptsize] {$\psi'_i$} ($(engine.south)+(0.45,0)$);
    \end{tikzpicture}%
    }
    \caption{Overview of the hardware accelerator. The data flow starts from the CPU, where the user programs the quantum circuit. The thick arrows indicate buses, while the thin arrows indicate wires.}
    \label{fig:hw_block}
\end{figure}

To prevent re-synthesis of the circuit for the FPGA upon every change to a quantum circuit, a HW-SW co-design based approach has been implemented, whose block diagram is depicted in Figure \ref{fig:hw_block}. The CPU represents two ARM Cortex-A9 cores that are present on the Zynq-7000 SoC, where the quantum circuit can be initialised by a user. During the initialisation, the number of qubits gets set in a shared register between the CPU and the programmable logic (PL), which is used to set the loop limits for the algorithms used to apply the quantum gates. Based on the gates that are used, 32-bit instructions are dispatched to a BRAM, designated as the Instruction BRAM, through an AXI-Lite channel. These instructions are decoded inside the Gate Engine, which carries out the relevant operations. 

The gate engine is directly connected to one port of the data BRAM, and the other port is connected to the data BRAM through a MUX. Using both ports, independent elements from the state vector can be read, processed and written in parallel, speeding up the compute. The MUX allows the CPU to access the data BRAM when there are no gate operations being applied, through the PL Busy signal. The gate engine is connected to an Arithmetic Unit (AU) to apply gates which require trigonometric operations. Finally, shared registers for control, status, instruction count are used to keep the CPU informed of the operations applied by the PL, and a cycle count register is used to store the number of cycles required to execute the instructions.

\subsection{Gate Engine}
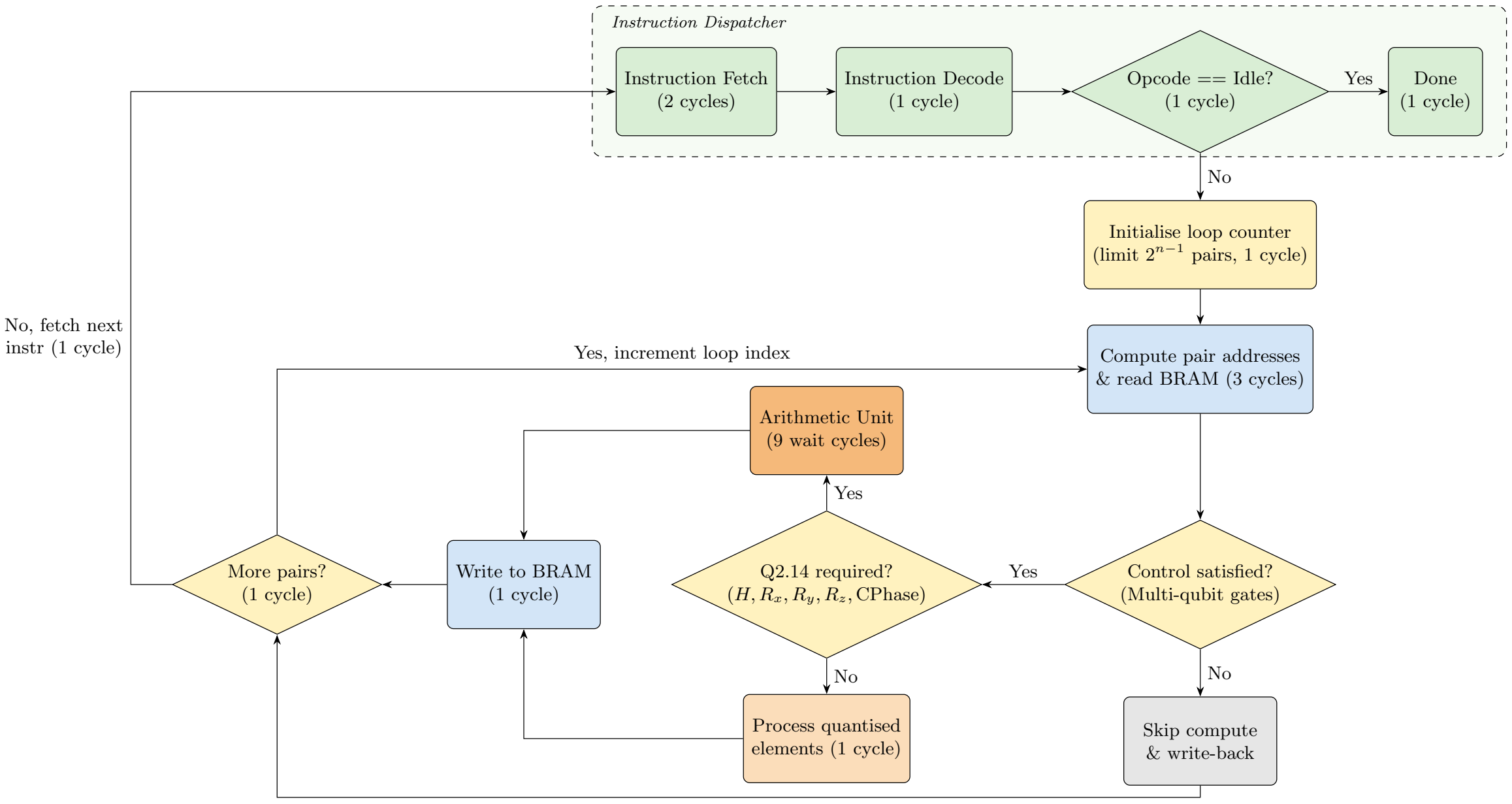
\begin{figure}[!t]
    \centering
    \resizebox{0.95\textwidth}{!}{%
    \begin{tikzpicture}[
        node distance=7mm and 10mm,
        >=Stealth,
        font=\small,
        proc/.style={rectangle, rounded corners=3pt, draw, align=center, minimum height=15mm, minimum width=26mm, inner sep=4pt},
        dec/.style={diamond, aspect=2.1, draw, align=center, inner sep=2pt},
    ]
        % Instruction Dispatcher
        \node[proc, fill=cCtl] (fetch) {Instruction Fetch\\(2 cycles)};
        \node[proc, fill=cCtl, right=of fetch] (decode) {Instruction Decode\\(1 cycle)};
        \node[dec, fill=cCtl, right=of decode] (idle) {Opcode == Idle?\\(1 cycle)};
        \node[proc, fill=cCtl, right=of idle, minimum width=16mm] (done) {Done\\(1 cycle)};

        \draw[->] (fetch) -- (decode);
        \draw[->] (decode) -- (idle);
        \draw[->] (idle) -- node[above] {Yes} (done);

        % Gate Engine
        \node[proc, fill=cReg, below=8mm of idle] (init) {Initialise loop counter\\(limit $2^{n-1}$ pairs, 1 cycle)};
        \node[proc, fill=cMem, below=6mm of init] (addr) {Compute pair addresses\\\& read BRAM (3 cycles)};
        \node[dec, fill=cReg, below=18mm of addr] (ctrl) {Control satisfied?\\(Multi-qubit gates)};
        \node[proc, fill=cPS, below=8mm of ctrl] (skip) {Skip compute\\\& write-back};
        \node[dec, fill=cReg, left=14mm of ctrl] (q214) {Q2.14 required?\\($H, R_x, R_y, R_z, \text{CPhase}$)};
        \node[proc, fill=cAU, above=6mm of q214] (au) {Arithmetic Unit\\(9 wait cycles)};
        \node[proc, fill=cCmp, below=6mm of q214] (fast) {Process quantised\\elements (1 cycle)};
        \node[proc, fill=cMem, left=12mm of q214] (write) {Write to BRAM\\(1 cycle)};
        \node[dec, fill=cReg, left=11mm of write] (more) {More pairs?\\(1 cycle)};

        \begin{scope}[on background layer]
            \draw[dashed, rounded corners=5pt, fill=cCtl!25] ($(fetch.north west)+(-4mm,7mm)$) rectangle ($(done.south east)+(4mm,-3.5mm)$);
            \node[anchor=north west, font=\footnotesize\itshape] at ($(fetch.north west)+(-2mm,6.5mm)$) {Instruction Dispatcher};
        \end{scope}

        \draw[->] (idle) -- node[right] {No} (init);
        \draw[->] (init) -- (addr);
        \draw[->] (addr) -- (ctrl);
        \draw[->] (ctrl) -- node[right] {No} (skip);
        \draw[->] (ctrl) -- node[above] {Yes} (q214);
        \draw[->] (q214) -- node[right] {Yes} (au);
        \draw[->] (q214) -- node[right] {No} (fast);
        \draw[->] (au) -| (write);
        \draw[->] (fast) -| (write);
        \draw[->] (write) -- (more);
        \draw[->] (skip.south) -- ++(0,-2mm) -| (more.south);
        \draw[->] (more.north) |- node[pos=0.75, above] {Yes, increment loop index} (addr.west);
        \draw[->] (more.west) -- ++(-7mm,0) |- node[pos=0.25, left, align=center] {No, fetch next\\instr (1 cycle)} (fetch.west);
    \end{tikzpicture}%
    }
    \caption{Instruction flow from the instruction dispatcher, shown in the dashed rectangle, and data flow within the gate engine with clock cycle counts per step, giving 4 cycles/pair when control is skipped, 6 cycles/pair on the fast path, and 15 cycles/pair via the AU, i.e., the 6-cycle loop plus 9 pipeline wait cycles in the AU. Q2.14 fixed-point conversion is used only for the gates in Section \ref{subsubsec:q2.14_gates}. Processing of native quantised elements follows Algorithm \ref{alg:single_qubit_gate}.}
    \label{fig:gate_engine}
\end{figure}

The gate engine acts upon the instructions sent by the instruction dispatcher. All the algorithms rely on iterating over the $2^{n-1}$ pairs of elements in the state vector, reading the elements from the data BRAM, and then applying the gate algorithms, as shown in Figure \ref{fig:gate_engine}. The process typically takes 6 cycles, where three cycles are spent on the BRAM read, i.e., one to issue the address and two for the BRAM's two-cycle read latency. The new values of the elements get computed in the fourth cycle, and the fifth cycle is used to write the data back to the BRAM. The loop index gets incremented on the sixth cycle, till the algorithm completes; unmatched pairs in controlled gates skip computation and write-back in 4 cycles. Gates that require trigonometric operations require 15 cycles per pair and have been explained in Section \ref{subsubsec:q2.14_gates}.

\subsubsection{Single Qubit Gates using the Quantised Data Type}
\begin{figure}[!t]
    \centering
    \resizebox{0.4\textwidth}{!}{%
    \begin{tikzpicture}[
        >=Stealth,
        font=\small,
        mux/.style={trapezium, trapezium left angle=70, trapezium right angle=70, shape border rotate=270, draw, minimum width=12mm, minimum height=9mm, inner sep=2pt},
        adder/.style={circle, draw, inner sep=1pt, minimum size=6mm},
    ]
        \node[mux, fill=cMem] (m1) at (3.8, 5.4) {};
        \node[mux, fill=cMem] (m2) at (3.8, 3.6) {};
        \node[mux, fill=cPink] (m3) at (3.8, 0.9) {};
        \node[mux, fill=cPink] (m4) at (3.8, -0.9) {};

        % Pin labels
        \foreach \m in {m1,m2,m3,m4}{
            \node[font=\scriptsize, anchor=west] at ($(\m.west)+(0.05,0.32)$) {0};
            \node[font=\scriptsize, anchor=west] at ($(\m.west)+(0.05,-0.32)$) {1};
        }

        % Select line
        \node[align=center, draw, rounded corners=2pt, fill=cCtl, inner sep=3pt] (swap) at (3.8, 7) {Swap Enable\\($X, Y, \text{CNOT}$)};
        \draw[->] (swap.south) -- (m1.north);
        \draw[->] (m1.south) -- (m2.north);
        \draw[->] (m2.south) -- (m3.north);
        \draw[->] (m3.south) -- (m4.north);

        % Theta inputs & swapped routing
        \coordinate (t0) at (0.3, 5.72);
        \coordinate (t1) at (0.3, 3.92);
        \node[left] at (t0) {$\theta_{i_0}$};
        \node[left] at (t1) {$\theta_{i_1}$};

        \draw[->] (t0) -- ($(m1.west)+(0,0.32)$);
        \draw[->] (1.4, 5.72) node[circle, fill, inner sep=1.2pt] {} |- ($(m2.west)+(0,-0.32)$);
        \draw[->] (t1) -- ($(m2.west)+(0,0.32)$);
        \draw[->] (2.0, 3.92) node[circle, fill, inner sep=1.2pt] {} |- ($(m1.west)+(0,-0.32)$);

        \draw[->] (m1.east) -- ++(1.0,0) node[right] {$\theta'_{i_0}$};
        \draw[->] (m2.east) -- ++(1.0,0) node[right] {$\theta'_{i_1}$};

        % Phi inputs, adders & swapped routing
        \coordinate (p0) at (-0.8, 1.22);
        \coordinate (p1) at (-0.8, -0.58);
        \node[left] at (p0) {$\varphi_{i_0}$};
        \node[left] at (p1) {$\varphi_{i_1}$};

        \node[adder, fill=cPink] (add0) at (0.3, 1.22) {$+$};
        \node[adder, fill=cPink] (add1) at (0.3, -0.58) {$+$};
        \node[above=5mm of add0, font=\footnotesize] (off0) {Offset ($Y$)};
        \node[below=5mm of add1, font=\footnotesize] (off1) {Offset ($Y,Z,S,T$)};
        \draw[->] (off0) -- (add0);
        \draw[->] (off1) -- (add1);
        \draw[->] (p0) -- (add0);
        \draw[->] (p1) -- (add1);

        \draw[->] (add0.east) -- ($(m3.west)+(0,0.32)$);
        \draw[->] (1.4, 1.22) node[circle, fill, inner sep=1.2pt] {} |- ($(m4.west)+(0,-0.32)$);
        \draw[->] (add1.east) -- ($(m4.west)+(0,0.32)$);
        \draw[->] (2.0, -0.58) node[circle, fill, inner sep=1.2pt] {} |- ($(m3.west)+(0,-0.32)$);

        \draw[->] (m3.east) -- ++(1.0,0) node[right] {$\varphi'_{i_0}$};
        \draw[->] (m4.east) -- ++(1.0,0) node[right] {$\varphi'_{i_1}$};
    \end{tikzpicture}
    
    }
    \caption{Fast-path datapath using MUX pairs to swap elements and modular adders to apply phase offsets following Equations \ref{eqn:x_gate}--\ref{eqn:t_gate}. When Swap Enable is asserted, i.e., for $X$, $Y$, and $\text{CNOT}$, input $1$ is selected so $i_0$ and $i_1$ are exchanged.}
    \label{fig:fast_gates}
\end{figure}
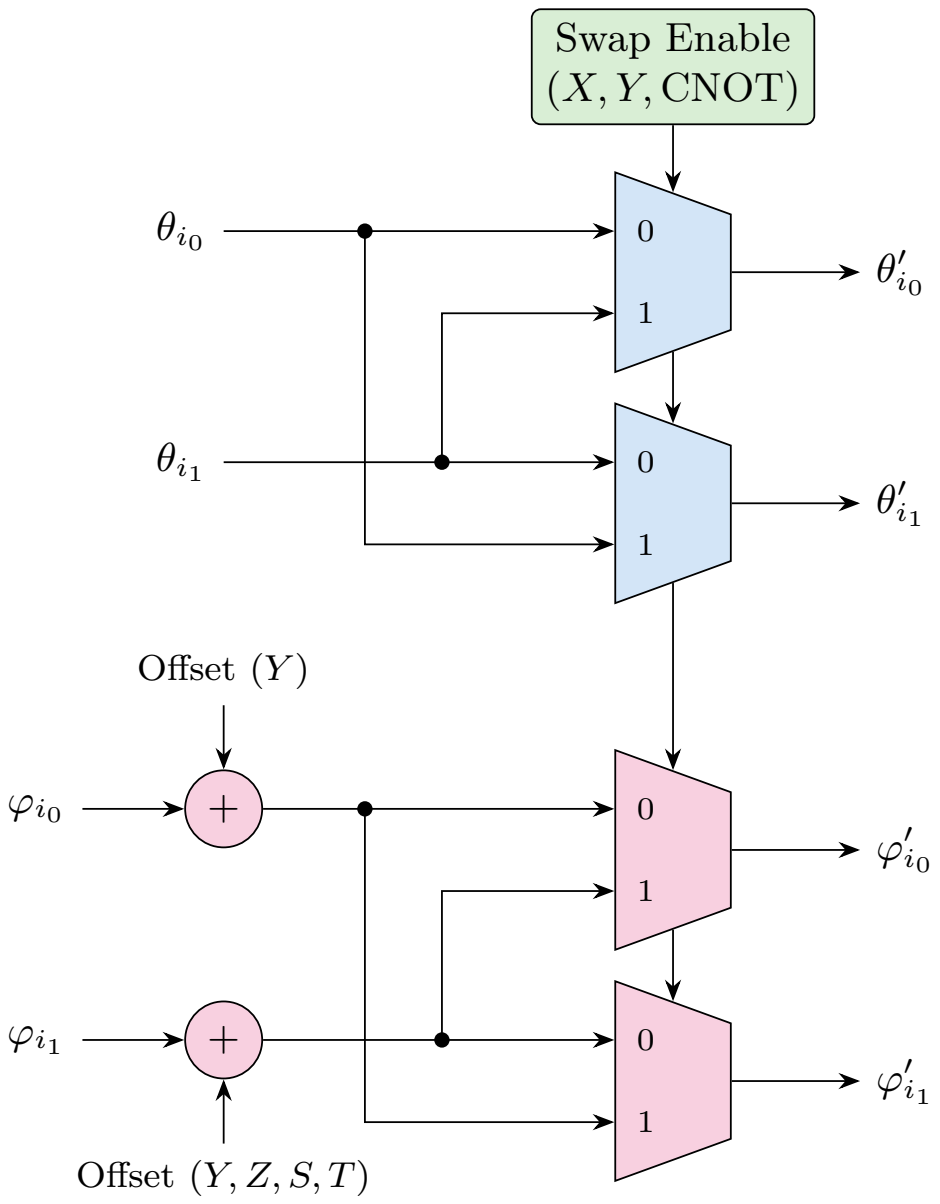

The Pauli X, Y and Z gates, along with the S, T, CNOT and CCNOT gates can be executed without having to convert from the proposed quantised data type. Let $(\theta_{i_0}, \varphi_{i_0})$ represent $\psi_{i_0}$, the $i_0$-th element of the state vector, and likewise, $(\theta_{i_1}, \varphi_{i_1})$ represent $\psi_{i_1}$, the $i_1$-th element. Then, the single gates are implemented using Algorithm \ref{alg:single_qubit_gate}, where $U$ is a unitary operation, and can be described by Equations \ref{eqn:x_gate} through \ref{eqn:t_gate}. This algorithm has been modified from the one used in Intel-QS \cite{Guerreschi2020}, and the implemented algorithms have a space complexity of $O(1)$ and a time complexity of $O(2^n)$, with $n$ being the number of qubits. The algorithm is executed using the circuit shown in Figure \ref{fig:fast_gates}.

\begin{algorithm}
    \caption{Single-Qubit Gate}
    \label{alg:single_qubit_gate}
    \KwInput{quantum state $\ket{\psi}$, operation $U$, target qubit $t$, $n$ qubits}
    \KwOutput{updated quantum state $\ket{\psi'}$}
        $mask \leftarrow 2^t$\;
        \For{$\ell \leftarrow 0$ \KwTo $2^{n-1} - 1$}
        {
            $lower \leftarrow \ell \;\&\; (mask - 1)$ \;
            $upper \leftarrow (\ell \;\&\; {\sim}(mask - 1)) \ll 1$ \;
            $i_0 \leftarrow upper \;|\; lower$ \;
            $i_1 \leftarrow i_0 \;|\; mask$ \;
            $(\psi'_{i_0},\; \psi'_{i_1}) \leftarrow U(\psi_{i_0},\; \psi_{i_1})$ \tcp*{Equations \ref{eqn:x_gate} - \ref{eqn:t_gate}}
        }
\end{algorithm}

\paragraph{Pauli X}
To apply a Pauli X gate, the amplitudes of the two elements can be swapped, without altering their phases, as shown in Equation \ref{eqn:x_gate}. 

\begin{equation}
  \label{eqn:x_gate}
  \begin{aligned}
    (\theta_{i_0}', \varphi_{i_0}') \leftarrow (\theta_{i_1}, \varphi_{i_1})\\
    (\theta_{i_1}', \varphi_{i_1}') \leftarrow (\theta_{i_0}, \varphi_{i_0})
  \end{aligned}
\end{equation}

\paragraph{Pauli Y}
To apply a Pauli Y gate, the amplitudes of the two elements can be swapped, and the phases of $\pi/2$ and $3\pi/2$ are added, with $2^b \equiv 2\pi$ from the quantisation, as shown in Equation \ref{eqn:y_gate}.

\begin{equation}
    \label{eqn:y_gate}
    \begin{aligned}
        (\theta_{i_0}', \varphi_{i_0}') \leftarrow (\theta_{i_1}, (\varphi_{i_1} + 3 \times 2^{b-2})\ \text{mod}\ 2^b)\\
        (\theta_{i_1}', \varphi_{i_1}') \leftarrow (\theta_{i_0}, (\varphi_{i_0} + 2^{b-2})\ \text{mod}\ 2^b)
    \end{aligned}
\end{equation}

\paragraph{Pauli Z}
To apply a Pauli Z gate, the phase of the $i_1$-th element is flipped, as shown in Equation \ref{eqn:z_gate}.

\begin{equation}
    \label{eqn:z_gate}
    \begin{aligned}
        (\theta_{i_0}', \varphi_{i_0}') \leftarrow (\theta_{i_0}, \varphi_{i_0})\\
        (\theta_{i_1}', \varphi_{i_1}') \leftarrow (\theta_{i_1}, (\varphi_{i_1} + 2^{b-1})\ \text{mod}\ 2^b)
    \end{aligned}
\end{equation}

\paragraph{S Gate}
To apply an S gate, $2^{b-2}$ which corresponds to $\pi/2$, is added to the phase of the $i_1$-th element, as shown in Equation \ref{eqn:s_gate}.

\begin{equation}
    \label{eqn:s_gate}
    \begin{aligned}
        (\theta_{i_0}', \varphi_{i_0}') \leftarrow (\theta_{i_0}, \varphi_{i_0})\\
        (\theta_{i_1}', \varphi_{i_1}') \leftarrow (\theta_{i_1}, (\varphi_{i_1} + 2^{b-2})\ \text{mod}\ 2^b)
    \end{aligned}
\end{equation}

\paragraph{T Gate}
To apply a T gate, $2^{b-3}$ which corresponds to $\pi/4$ is added to the phase of the $i_1$-th element, as shown in Equation \ref{eqn:t_gate}.

\begin{equation}
    \label{eqn:t_gate}
    \begin{aligned}
        (\theta_{i_0}', \varphi_{i_0}') \leftarrow (\theta_{i_0}, \varphi_{i_0})\\
        (\theta_{i_1}', \varphi_{i_1}') \leftarrow (\theta_{i_1}, (\varphi_{i_1} + 2^{b-3})\ \text{mod}\ 2^b)
    \end{aligned}
\end{equation}

\begin{algorithm}[!t]
    \caption{CNOT Gate}
    \label{alg:cnot_gate}
    \KwInput{$\ket{\psi}$ in quantised polar form, control $c$, target $t$, $n$ qubits}
    \KwOutput{updated $\ket{\psi'}$}
        $N \leftarrow 2^n$\;
        $control\ mask \leftarrow 2^c$\;
        $target\ mask \leftarrow 2^t$\;
        \For{$i \leftarrow 0$ \KwTo $N - 1$}
        {
            \If{$i\ \&\ control\ mask \neq 0$}
            {
                $paired\ state \gets i \oplus target\ mask$\;
                \If{$paired\ state > i$}
                {
                    ${\psi_i} \longleftrightarrow {\psi_{paired\ state}}$;
                }
            }
        }
\end{algorithm}

\begin{algorithm}
    \caption{Swap Gate}
    \label{alg:swap_gate}
    \KwInput{$\ket{\psi}$ in quantised polar form, qubit $q_1$, qubit $q_2$, $n$ qubits}
    \KwOutput{updated $\ket{\psi'}$}
        $N \gets 2^n$\;
        $mask_1 \gets 2^{q_1}$\;
        $mask_2 \gets 2^{q_2}$\;
        \For{$i \gets 0$ \KwTo $N-1$}
        {
            $bit_1 \gets (i$ \& $mask_1) \neq 0$\;
            $bit_2 \gets (i$ \& $mask_2) \neq 0$\;
            \If{$bit_1 \neq bit_2$}
            {
                $paired\ state \gets i \oplus mask_1 \oplus mask_2$\;
                \If{$paired\ state > i$}
                {
                    ${\psi_i} \longleftrightarrow {\psi_{paired\ state}}$;
                }
            }
        }
\end{algorithm}

\subsubsection{Multi-qubit Gates}
The implementation used in Intel-QS \cite{Guerreschi2020} can be directly used for multi-qubit gates. Algorithms \ref{alg:cnot_gate} and \ref{alg:swap_gate} show the general state-index formulation for the Controlled-NOT and SWAP gates, respectively. In hardware, CNOT and CCNOT reuse the $2^{n-1}$-pair loop of Algorithm \ref{alg:single_qubit_gate} with control masks via logical AND operations, with the swap operation performed by the circuit shown in Figure \ref{fig:fast_gates} and unmatched pairs skipped in 4 cycles. The SWAP gate can also be implemented as shown in Algorithm \ref{alg:swap_gate}, where it is checked if the two target-qubit index bits differ, i.e., $bit_1 \neq bit_2$, followed by a swap operation, or decomposed into three CNOT gates.

\subsubsection{Single Qubit Gates Requiring Fixed Point Representation}
\label{subsubsec:q2.14_gates}
The Hadamard gate, arbitrary rotation gates and their controlled counterparts cannot be applied directly on the quantised data type. This is because these gates simultaneously operate on both the amplitude and the phase of each element. To support these gates, the quantised polar form is temporarily converted to the cartesian form with Q2.14 fixed point representation. Once the updated elements have been computed, they are converted back into the quantised polar form and stored, as shown in Algorithm \ref{alg:trig_single_qubit_gates}, with the element selection procedure remaining the same as in Algorithm \ref{alg:single_qubit_gate}, and require 15 cycles per pair in hardware. All elements of the gate matrices are stored in the Q2.14 format as well. Polar form has not been used with Q2.14 since it makes addition during matrix multiplication difficult, and additionally cartesian form linearises the matrix multiplication.

\begin{algorithm}[!t]
    \caption{Single-Qubit Gates Requiring Q2.14 Representation ($H$, $R_x$, $R_y$, $R_z$)}
    \label{alg:trig_single_qubit_gates}
    \KwInput{$\ket{\psi}$ in quantised polar form $(\theta_k, \varphi_k)$, gate matrix $U$, target $t$, $n$ qubits}
    \KwOutput{updated $\ket{\psi'}$}
    $mask \leftarrow 2^t$\;
    \For{$\ell \leftarrow 0$ \KwTo $2^{n-1} - 1$}
    {
        $lower \leftarrow \ell \;\&\; (mask - 1)$ \;
        $upper \leftarrow (\ell \;\&\; {\sim}(mask - 1)) \ll 1$ \;
        $i_0 \leftarrow upper \;|\; lower$ \;
        $i_1 \leftarrow i_0 \;|\; mask$ \;

        $c_{i_0} \leftarrow \cos\!\left(\dfrac{\pi \cdot \theta_{i_0}}{2^b}\right) \exp\left(\dfrac{j\pi\varphi_{i_0}}{2^{b-1}}\right)$\;
        $c_{i_1} \leftarrow \cos\!\left(\dfrac{\pi \cdot \theta_{i_1}}{2^b}\right) \exp\left(\dfrac{j\pi\varphi_{i_1}}{2^{b-1}}\right)$\;

        $c'_{i_0} \leftarrow U_{00}\, c_{i_0} + U_{01}\, c_{i_1}$\;
        $c'_{i_1} \leftarrow U_{10}\, c_{i_0} + U_{11}\, c_{i_1}$\;

        $\theta'_{i_0} \leftarrow \dfrac{2^b}{\pi}\cos^{-1}\left(|c'_{i_0}|\right)$\;
        $\varphi'_{i_0} \leftarrow \dfrac{2^{b-1}}{\pi}\angle c'_{i_0}$\;
        \If{$\varphi'_{i_0} < 0$}
        {
            $\varphi'_{i_0} \leftarrow \varphi'_{i_0} + 2^b$
        }

        $\theta'_{i_1} \leftarrow \dfrac{2^b}{\pi}\cos^{-1}\left(|c'_{i_1}|\right)$\;
        $\varphi'_{i_1} \leftarrow \dfrac{2^{b-1}}{\pi}\angle c'_{i_1}$\;
        \If{$\varphi'_{i_1} < 0$}
        {
            $\varphi'_{i_1} \leftarrow \varphi'_{i_1} + 2^b$
        }
    }
\end{algorithm}

% To ensure that timing constraints are met, Algorithm \ref{alg:trig_single_qubit_gates} gets executed through a 7-stage pipeline, adding 9 wait cycles to the 6-cycle loop for 15 cycles per pair in total, comprising the following steps:
% \begin{enumerate}
%     \item Obtain the values of $\cos\!\left(\dfrac{\pi \cdot \theta_{i}}{2^b}\right)$ and $\exp\left(\dfrac{j\pi\varphi_{i}}{2^{b-1}}\right)$ in Q2.14 using a LUT.
%     \item Convert to rectangular coordinates.
%     \item Store unpacked Q2.14 operands in 32-bit registers to avoid using combinational logic when using DSP slices.
%     \item Matrix multiplication, using DSP slices with registered products, where $U$ is $H$, $R_x$, $R_y$, $R_z$, or $\text{CPhase}$.
%     \item Convert the output of step 4 from Q2.14 based number to $\theta_i$ using LUTs.
%     \item Convert the output of steps 4 and 5 from Q2.14 based number to $\varphi_i$ using LUTs. 
%     \item Store the results in the format shown in Equation \ref{eqn:bram_packing}.
% \end{enumerate}

The parameters $\theta_i$ and $\varphi_i$ are read from the BRAM and the conversion from the quantised polar form to Q2.14 is performed using LUTs, where the radius is computed as $\cos({\pi \cdot \theta_{i}}/{2^b})$ and the phase as $\exp({j\pi\varphi_{i}}/{2^{b-1}})$. 1D LUTs, requiring $2^b$ entries, and multipliers have been used, which have a lookup latency of one cycle. CORDIC has not been used since it is an iterative process and increases the time required. The downside is that four DSP slices are used solely to unpack the quantised polar form to Q2.14 cartesian form, and that the input LUT requirements change as $O(2^b)$, while output conversion uses a $1025$-entry $\arccos$ LUT indexed by $\text{mag}_{\text{approx}} \gg 4$, a $128$-entry reciprocal LUT, and a $256$-entry $\tan^{-1}$ LUT. The last entry of the $\arccos$ LUT, i.e., index $1024$, is reached when the estimated magnitude saturates at unity and maps to $\theta=0$.

The unpacked amplitudes $c_{i_0}$ and $c_{i_1}$ are stored in 32-bit registers before being passed onto the DSP-based multipliers where $c'_{i_0}$ and $c'_{i_1}$ are computed. Registering both the inputs and products allows the mapping onto internal DSP slice registers, avoiding combinational timing violations and supporting arbitrary $2 \times 2$ gates without re-synthesis.

While converting back from Q2.14 to the quantised polar forms, the magnitude and phase are estimated, since Q2.14 represents complex numbers in the cartesian form. Reconstructing the radial angle code $\theta' = (2^b/\pi)\cos^{-1}(|c'|)$ requires extracting the Euclidean magnitude $|c'| = \sqrt{\text{Re}(c')^2 + \text{Im}(c')^2}$ to index the inverse cosine look-up table. However, computing an exact square root in hardware requires substantial logic resources and pipeline latency. To maintain single-cycle arithmetic throughput and avoid consuming additional DSP slices, the Arithmetic Unit (AU) computes a linear vector-magnitude approximation \cite{Lyons2010}, which is described by Equation \ref{eqn:mag_approx}, and implemented using only comparators, multiplexers, and a single arithmetic right-shift.

% In Algorithm \ref{alg:trig_single_qubit_gates}, each element of the quantum state vector $\ket{\psi} = \sum_k c_k \ket{k}$ is represented by a complex amplitude $c_k = r_k e^{j\phi_k}$. During the fixed-point conversion in Steps 1--2, paired elements are converted into Cartesian coordinates as $c = \text{Re}(c) + j\,\text{Im}(c)$ in Q2.14 format. Following the matrix multiplication in Step 4, the updated complex amplitude element $c' = \text{Re}(c') + j\,\text{Im}(c')$ must be converted back to the quantised polar form $(\theta', \varphi')$ in Steps 5--6. Reconstructing the radial angle code $\theta' = (2^b/\pi)\cos^{-1}(|c'|)$ requires extracting the Euclidean magnitude $|c'| = \sqrt{\text{Re}(c')^2 + \text{Im}(c')^2}$ to index the inverse cosine look-up table. However, computing an exact square root in hardware requires substantial logic resources and pipeline latency. To maintain single-cycle arithmetic throughput and avoid consuming additional DSP slices, the Arithmetic Unit (AU) computes a linear vector-magnitude approximation \cite{Lyons2010}, which is described by Equation \ref{eqn:mag_approx}, and implemented using only comparators, multiplexers, and a single arithmetic right-shift.

\begin{equation}
mag_{\text{approx}} = \max(|\text{Re}(c')|, |\text{Im}(c')|) + \left\lfloor\frac{1}{2}\min(|\text{Re}(c')|, |\text{Im}(c')|)\right\rfloor
\label{eqn:mag_approx}
\end{equation}

This approximation introduces a deterministic magnitude approximation error \cite{Lyons2010}. Ignoring sub-LSB integer truncation in Equation \ref{eqn:mag_approx}, the estimator never underestimates the true Euclidean magnitude of the state element, i.e., $mag_{\text{approx}} \ge |c'|$: while exact when $c'$ lies along the real or imaginary axis, it overestimates the magnitude for off-axis states, reaching a peak overestimation of $+11.8\%$ and an average bias of approximately $+8.7\%$, averaged over the angle in a single octant.

This positive bias directly leads to an amplitude reconstruction error when converting back to the quantised parameter $\theta'$. Because the inverse cosine function $\arccos(x)$ is monotonically decreasing, indexing the look-up table with an inflated magnitude $mag_{\text{approx}} \ge |c'|$ causes the retrieved angle code $\theta'$ to be systematically underestimated. When this stored code is subsequently unpacked into an amplitude in downstream gate operations via $r = \cos(\pi\theta/2^b)$, the smaller angle code maps back to an inflated state amplitude, $r \ge |c'|$. Unlike classical floating-point roundoff errors that fluctuate symmetrically around zero, this one-sided hardware bias drives cumulative norm inflation across consecutive gate layers requiring fixed-point conversion, until bounded by the hardware saturation limit, $r \le 1.0$.

In parallel with magnitude estimation, the quantised phase $\varphi' = (2^{b-1}/\pi)\angle c'$ is recovered from $c' = \text{Re}(c') + j\,\text{Im}(c')$. Evaluating $\tan^{-1}(\text{Im}(c')/\text{Re}(c'))$ across $[0, 2\pi)$ directly in hardware requires a slow division circuit and a large LUT, or iterative methods such as CORDIC that increase latency. Instead, the AU lets $M = \max(|\text{Re}(c')|, |\text{Im}(c')|)$ and $m = \min(|\text{Re}(c')|, |\text{Im}(c')|)$ so that the ratio $m/M \in [0, 1]$ restricts the calculation to the first octant $[0, \pi/4]$. Both $M$ and $m$ are shifted by the same amount to keep the denominator within a fixed bit range without changing their ratio, allowing $m/M$ to be computed by multiplying normalised $m$ with $1/M$ from a $128$-entry reciprocal LUT, which exploits an implicit leading bit after normalisation. This ratio indexes a $256$-entry $\tan^{-1}$ LUT over $[0, \pi/4]$ to obtain a base angle $\varphi_0$, which is then mapped to the true quadrant over $[0, 2\pi)$ using the signs of $\text{Re}(c')$ and $\text{Im}(c')$ and whether $|\text{Re}(c')| \ge |\text{Im}(c')|$, following the fixed-point Atan2 method of \cite{Dinechin2015}.

Exploiting octant symmetry reduces the $\tan^{-1}$ LUT size by $8\times$, and using a reciprocal LUT avoids division stalls so that phase recovery completes in fixed pipeline cycles. The trade-offs are an extra multiplier and a small reciprocal LUT per element, along with minor phase quantisation error at very small amplitudes where shifting discards precision. Finally, the updated polar pairs $(\theta'_{i_0}, \varphi'_{i_0})$ and $(\theta'_{i_1}, \varphi'_{i_1})$ are written back to BRAM.

\section{Results and Analysis}
\label{sec:results}
As mentioned in Section \ref{sec:hw_accelerator}, the accelerator was benchmarked against an ARM Cortex-A9 operating at 667\,MHz, with its global timer at 333\,MHz, and the gate engine clocked at 50\,MHz on a Zynq 7020. Each test was executed both in HW and SW, with the same gate sequences operating on the quantised state vector. Cycle counts to apply single qubit gates onto all qubits were read from an on-chip counter to measure the HW performance, and SW performance was measured using the ARM global timer. The benchmark consists of Pauli-X and Pauli-Z gates on all qubits to validate operating on the quantised state vector directly, Hadamard gate to validate the performance when data type conversions are required, and a CNOT cascade, i.e., $\text{CNOT}_{i \to i+1}$ for $i=0\dots n-2$ starting from $\ket{10\ldots0}$, to validate controlled-gate performance. Finally, an all qubit QFT was performed, where each qubit was first inverted to set up the state $\ket{11...1}$. Controlled-phase angles are stored as 8-bit codes with a resolution of $\pi/128$ in both HW and SW, so rotations by $\pi/2^{d}$ with $d \ge 8$ round to zero and are dropped. The QFT is therefore exact for $n \le 8$ and an approximate QFT for $n = 9, 10$. The same analyses were performed for Qiskit Aer and Cirq \texttt{qsim}, both of which were configured to use statevector simulations to ensure like for like comparisons. They were executed on an AMD Ryzen 5 5600G CPU running at about 4\,GHz on one thread on Fedora Linux 42.

The post-implementation resource utilisation, meeting timing at 50\,MHz with 3.348\,ns worst negative slack, and power estimates are summarised in Table \ref{tab:utilisation}. The total on-chip SoC power is 1.732\,W, with the dynamic power accounting for 1.592\,W and the static device power consuming 0.140\,W, of which the programmable-logic accelerator itself consumes 53\,mW while 1.527\,W is consumed by the PS7/DDR subsystem. All figures are taken from the same implementation run.

\begin{table}
    \centering
    \caption{Post-Implementation Resource Utilisation on Zynq-7020}
    \label{tab:utilisation}
    \begin{tabular}{cccc}
        \hline
        Resource & Utilisation & Available & Utilisation (\%) \\
        \hline \hline
        Slice LUTs       & 3,550                & 53,200             & 6.67\%                    \\ \hline
        Slice Registers  & 2,413                & 106,400            & 2.27\%                    \\ \hline
        Block RAM (BRAM) & 6.5                  & 140                & 4.64\%                    \\ \hline
        DSP Slices       & 54                   & 220                & 24.55\%                   \\ \hline
    \end{tabular}
\end{table}

\subsection{Performance Comparisons}
\begin{figure}
    \begin{subfigure}{0.48\textwidth}
        \begin{tikzpicture}
            \begin{axis}[
                title={H Gate},
                xlabel={Number of Qubits},
                ylabel={Execution Time ($\mu s$)},
                xmin=2, xmax=10,
                ymode=log,
                legend pos=north west,
                legend style={font=\tiny},
                grid=major,
                width=0.95\textwidth,
                height=0.95\textwidth,
            ]
            \addplot[red, thick, mark=square*] table[col sep=comma, x=Qubits, y=SW_us] {results/h_gate_benchmark.csv};
            \addplot[blue, thick, mark=triangle*] table[col sep=comma, x=Qubits, y=HW_us] {results/h_gate_benchmark.csv};
            \addplot[teal, thick, mark=diamond*] table[col sep=comma, x=Qubits, y=Cirq_qsim_1T_us] {results/h_gate_benchmark.csv};
            \addplot[orange, thick, mark=pentagon*] table[col sep=comma, x=Qubits, y=Qiskit_SV_1T_us] {results/h_gate_benchmark.csv};
            \legend{SW (ARM @ 667\,MHz), HW (FPGA @ 50\,MHz), Cirq qsim (Ryzen 5600G @ 4\,GHz), Qiskit Aer (Ryzen 5600G @ 4\,GHz)}
            \end{axis}
        \end{tikzpicture}
        \caption{}
        \label{fig:benchmark_h}
    \end{subfigure}\hfill
    \begin{subfigure}{0.48\textwidth}
        \begin{tikzpicture}
            \begin{axis}[
                title={CNOT Gate},
                xlabel={Number of Qubits},
                ylabel={Execution Time ($\mu s$)},
                xmin=2, xmax=10,
                ymode=log,
                legend pos=north west,
                legend style={font=\tiny},
                grid=major,
                width=0.95\textwidth,
                height=0.95\textwidth,
            ]
            \addplot[red, thick, mark=square*] table[col sep=comma, x=Qubits, y=SW_us] {results/cnot_gate_benchmark.csv};
            \addplot[blue, thick, mark=triangle*] table[col sep=comma, x=Qubits, y=HW_us] {results/cnot_gate_benchmark.csv};
            \addplot[teal, thick, mark=diamond*] table[col sep=comma, x=Qubits, y=Cirq_qsim_1T_us] {results/cnot_gate_benchmark.csv};
            \addplot[orange, thick, mark=pentagon*] table[col sep=comma, x=Qubits, y=Qiskit_SV_1T_us] {results/cnot_gate_benchmark.csv};
            \legend{SW (ARM @ 667\,MHz), HW (FPGA @ 50\,MHz), Cirq qsim (Ryzen 5600G @ 4\,GHz), Qiskit Aer (Ryzen 5600G @ 4\,GHz)}
            \end{axis}
        \end{tikzpicture}
        \caption{}
        \label{fig:benchmark_cnot}
    \end{subfigure}    
    \caption{Execution time required to execute (a) H Gate (b) CNOT Gate.}
\end{figure}
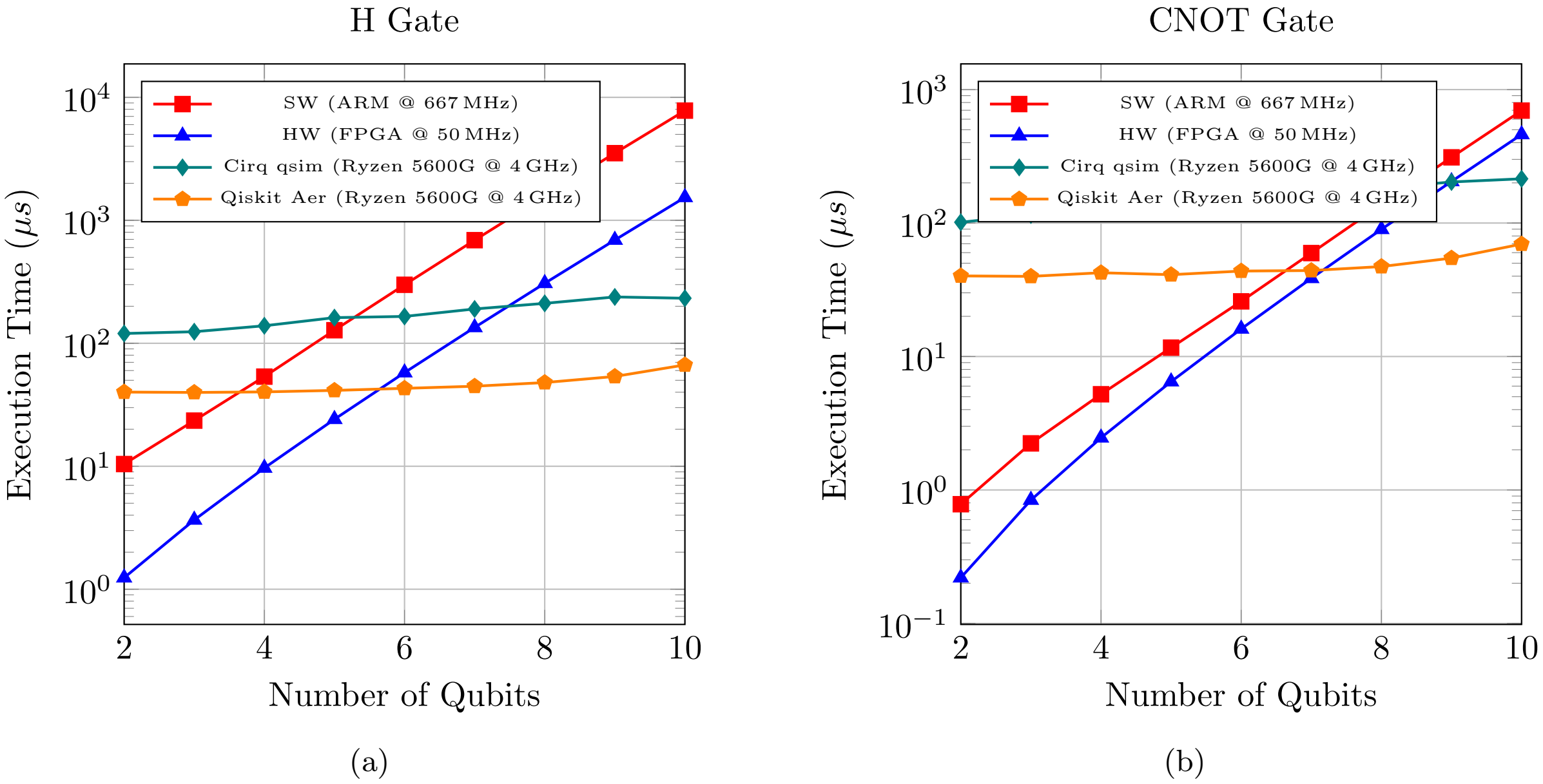

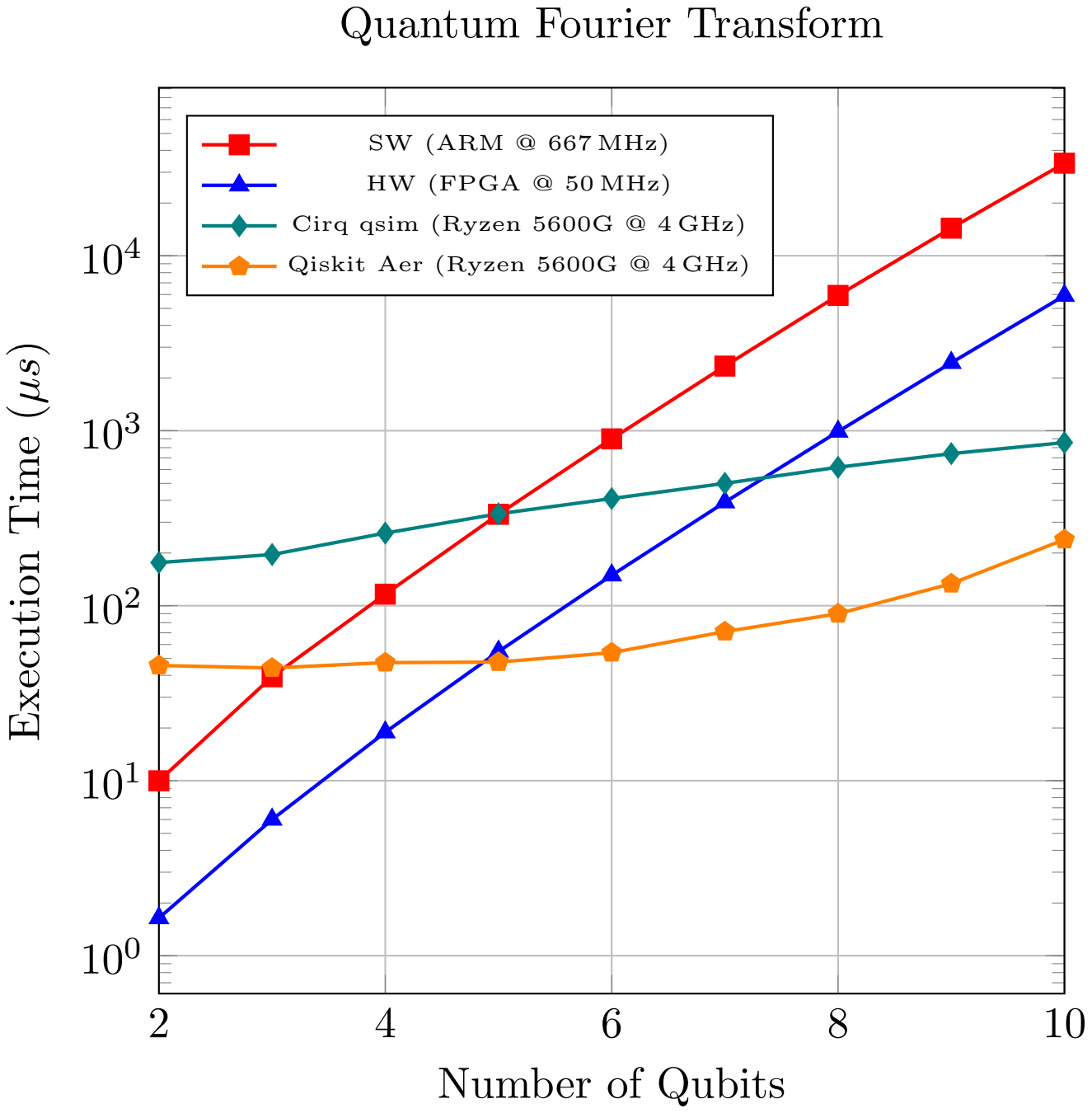
\begin{figure}
    \centering
    \begin{tikzpicture}
        \begin{axis}[
            title={Quantum Fourier Transform},
            xlabel={Number of Qubits},
            ylabel={Execution Time ($\mu s$)},
            xmin=2, xmax=10,
            ymode=log,
            legend pos=north west,
            legend style={font=\tiny},
            grid=major,
            width=0.55\textwidth,
            height=0.55\textwidth,
        ]
        \addplot[red, thick, mark=square*] table[col sep=comma, x=Qubits, y=SW_us] {results/qft_benchmark.csv};
        \addplot[blue, thick, mark=triangle*] table[col sep=comma, x=Qubits, y=HW_us] {results/qft_benchmark.csv};
        \addplot[teal, thick, mark=diamond*] table[col sep=comma, x=Qubits, y=Cirq_qsim_1T_us] {results/qft_benchmark.csv};
        \addplot[orange, thick, mark=pentagon*] table[col sep=comma, x=Qubits, y=Qiskit_SV_1T_us] {results/qft_benchmark.csv};
        \legend{SW (ARM @ 667\,MHz), HW (FPGA @ 50\,MHz), Cirq qsim (Ryzen 5600G @ 4\,GHz), Qiskit Aer (Ryzen 5600G @ 4\,GHz)}
        \end{axis}
    \end{tikzpicture}
    \caption{Execution time required to execute an all-qubit QFT.}
    \label{fig:benchmark_qft}
\end{figure}

Figures \ref{fig:benchmark_x} and \ref{fig:benchmark_z} show the time required to apply the Pauli X and Z gates, Figure \ref{fig:benchmark_h} shows the Hadamard gate, which requires data type conversions and trigonometric operations that are expensive to perform in SW, Figure \ref{fig:benchmark_cnot} shows the CNOT cascade on all qubits with the first qubit in the state $\ket{1}$, and Figure \ref{fig:benchmark_qft} shows the all-qubit QFT. The number of cycles taken, and hence the execution time, by the HW remains fixed for gates which use the same algorithm, with a variation in the operation performed. Table \ref{tab:performance} summarises the wall-clock results at $n=10$, while Table \ref{tab:cycles} gives the corresponding cycle counts. Since the HW and the ARM core run at 50\,MHz and 667\,MHz respectively, the cycle reduction reflects the architectural efficiency, while the wall-clock speedup is the meaningful comparison against the SW implementation of the same representation. The accelerator is, however, slower than both optimised simulators at all tested gates, which run on a CPU with an $80\times$ higher clock frequency than the HW and at which size the complete state vector fits in the CPU cache. The increase in time for the SW based simulators is at a much lower rate for $n \le 6$, most likely due to fixed Python/driver dispatch overhead, e.g., $\sim 40\,\mu\text{s}$ in Qiskit, and the state vector being able to fit in the CPU cache, thereby not having a high overhead to fetch the data from DRAM.

\begin{table}
    \centering
    \caption{Wall-clock performance of the accelerator at $n=10$, giving the HW execution time and the speedup against the SW implementation of the same representation on the ARM core, Qiskit Aer and Cirq qsim, the latter two each on one thread. Values below 1 indicate that the HW is slower.}
    \label{tab:performance}
    \resizebox{\textwidth}{!}{
        \begin{tabular}{ccccc}
            \hline
            Benchmark & HW time ($\mu$s) & Speedup vs.\ ARM SW & Speedup vs.\ Qiskit Aer & Speedup vs.\ Cirq qsim \\ \hline \hline
            X gate         & 614.6  & $2.2\times$ & $0.09\times$ & $0.33\times$ \\ \hline
            Z gate         & 614.6  & $1.3\times$ & $0.09\times$ & $0.33\times$ \\ \hline
            H gate         & 1536.2 & $5.1\times$ & $0.04\times$ & $0.15\times$ \\ \hline
            CNOT cascade   & 461.0  & $1.5\times$ & $0.15\times$ & $0.47\times$ \\ \hline
            QFT            & 5914.7 & $5.7\times$ & $0.04\times$ & $0.14\times$ \\ \hline
        \end{tabular}
    }
\end{table}

\begin{table}
    \centering
    \caption{Clock cycles taken by the HW at 50\,MHz and by the SW implementation of the same representation on the ARM core at 667\,MHz, along with the resulting cycle reduction. All benchmarks are at $n=10$ unless stated otherwise.}
    \label{tab:cycles}
    \begin{tabular}{cccc}
        \hline
        Benchmark & HW cycles & SW cycles & Cycle reduction \\ \hline \hline
        X gate         & 30,730  & 903,940    & $29.4\times$ \\ \hline
        Z gate         & 30,730  & 527,058    & $17.2\times$ \\ \hline
        H gate         & 76,810  & 5,199,412  & $67.7\times$ \\ \hline
        CNOT cascade   & 23,049  & 463,936    & $20.1\times$ \\ \hline
        QFT            & 295,735 & 22,523,062 & $76.2\times$ \\ \hline
        QFT, $n=3$     & 300     & 26,166     & $87.2\times$ \\ \hline
    \end{tabular}
\end{table}

The contribution of this work is therefore not a speed advantage over optimised simulators, but a representation that stores the state in $2b$ bits per amplitude instead of $128$, i.e., $2\,\text{KiB}$ instead of $16\,\text{KiB}$ at $n=10$. This only becomes decisive once the full-precision state no longer fits in the available memory, which is beyond the range of $n \le 10$ tested here, so scalability beyond $10$ qubits has not been demonstrated experimentally.

\begin{figure}
    \begin{subfigure}{0.48\textwidth}
        \begin{tikzpicture}
            \begin{axis}[
                title={X Gate},
                xlabel={Number of Qubits},
                ylabel={Execution Time ($\mu s$)},
                xmin=2, xmax=10,
                ymode=log,
                legend pos=north west,
                legend style={font=\tiny},
                grid=major,
                width=0.95\textwidth,
                height=0.95\textwidth,
            ]
            \addplot[red, thick, mark=square*] table[col sep=comma, x=Qubits, y=SW_us] {results/x_gate_benchmark.csv};
            \addplot[blue, thick, mark=triangle*] table[col sep=comma, x=Qubits, y=HW_us] {results/x_gate_benchmark.csv};
            \addplot[teal, thick, mark=diamond*] table[col sep=comma, x=Qubits, y=Cirq_qsim_1T_us] {results/x_gate_benchmark.csv};
            \addplot[orange, thick, mark=pentagon*] table[col sep=comma, x=Qubits, y=Qiskit_SV_1T_us] {results/x_gate_benchmark.csv};
            \legend{SW (ARM @ 667\,MHz), HW (FPGA @ 50\,MHz), Cirq qsim (Ryzen 5600G @ 4\,GHz), Qiskit Aer (Ryzen 5600G @ 4\,GHz)}
            \end{axis}
        \end{tikzpicture}
        \caption{}
        \label{fig:benchmark_x}
    \end{subfigure}\hfill
    \begin{subfigure}{0.48\textwidth}
        \begin{tikzpicture}
            \begin{axis}[
                title={Z Gate},
                xlabel={Number of Qubits},
                ylabel={Execution Time ($\mu s$)},
                xmin=2, xmax=10,
                ymode=log,
                legend pos=north west,
                legend style={font=\tiny},
                grid=major,
                width=0.95\textwidth,
                height=0.95\textwidth,
            ]
            \addplot[red, thick, mark=square*] table[col sep=comma, x=Qubits, y=SW_us] {results/z_gate_benchmark.csv};
            \addplot[blue, thick, mark=triangle*] table[col sep=comma, x=Qubits, y=HW_us] {results/z_gate_benchmark.csv};
            \addplot[teal, thick, mark=diamond*] table[col sep=comma, x=Qubits, y=Cirq_qsim_1T_us] {results/z_gate_benchmark.csv};
            \addplot[orange, thick, mark=pentagon*] table[col sep=comma, x=Qubits, y=Qiskit_SV_1T_us] {results/z_gate_benchmark.csv};
            \legend{SW (ARM @ 667\,MHz), HW (FPGA @ 50\,MHz), Cirq qsim (Ryzen 5600G @ 4\,GHz), Qiskit Aer (Ryzen 5600G @ 4\,GHz)}
            \end{axis}
        \end{tikzpicture}
        \caption{}
        \label{fig:benchmark_z}
    \end{subfigure}    
    \caption{Execution time required to execute (a) X Gate (b) Z Gate.}
\end{figure}
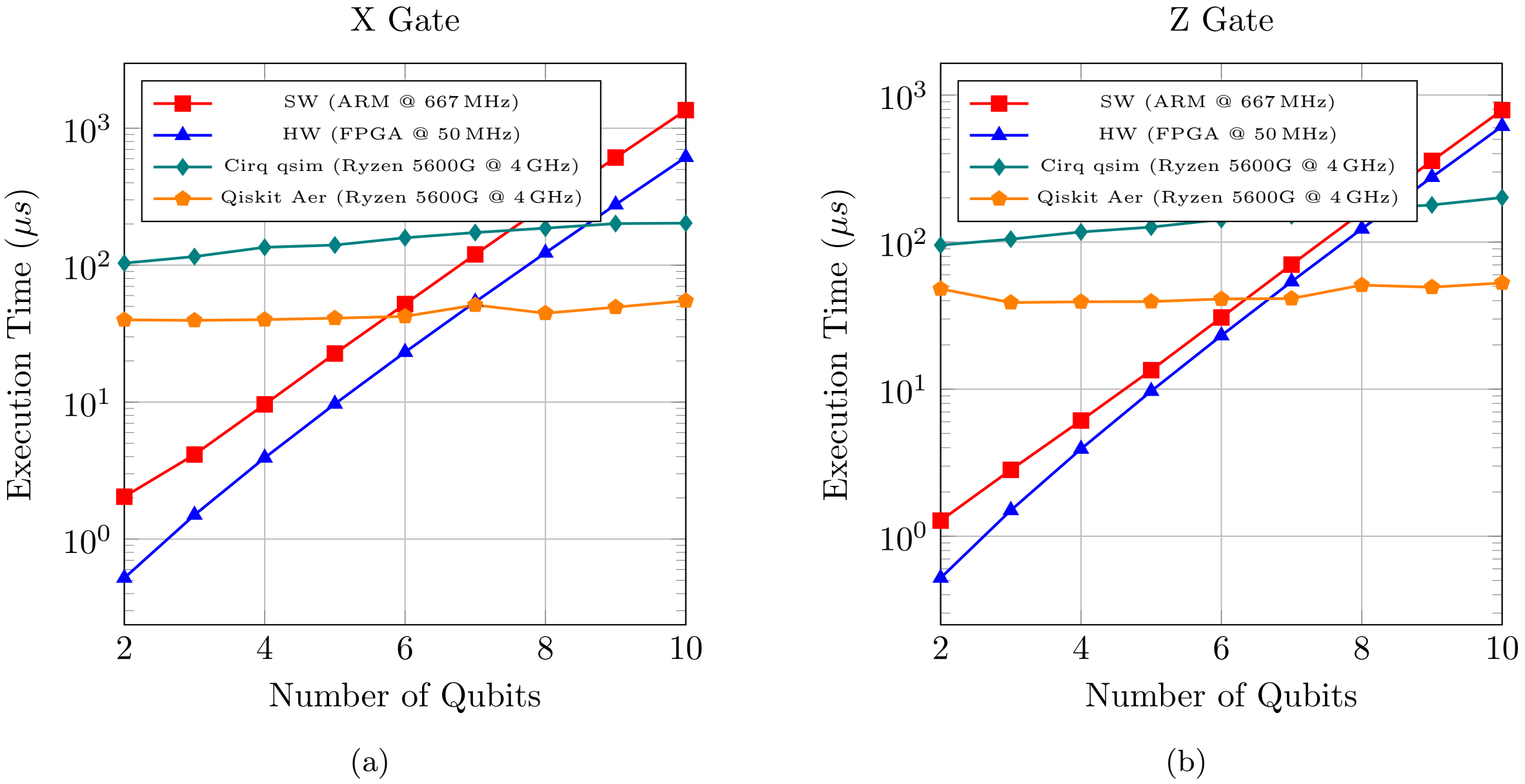

\subsection{Fidelity and Norm Conservation}
The fidelity and norm conservation of the quantised state vector $\ket{\hat{\psi}}$ were evaluated by reading the output state vector from BRAM back to SW and comparing against double precision floating point calculations $\ket{\psi}$, using the directional fidelity $F$, the state norm $\mathcal{N}$, and the $L_2$ error, as defined in Equation \ref{eqn:fidelity_metrics}.
\begin{equation}
    \label{eqn:fidelity_metrics}
    F = \frac{|\langle \psi \mid \hat{\psi} \rangle|^2}{\|\psi\|^2 \|\hat{\psi}\|^2}, \quad \mathcal{N} = \|\hat{\psi}\|^2 = \sum_{k=0}^{2^n-1} |\hat{\psi}_k|^2, \quad \varepsilon_{L_2} = \|\psi - \hat{\psi}\|_2.
\end{equation}
$F$ compares only the direction of the two vectors and is blind to the norm, so a state whose norm has drifted can still have $F = 1$. $F$ must therefore always be read together with $\mathcal{N}$, and both are reported.

For gates that operate directly on the quantised parameters without requiring data type conversions, including the Pauli X, Y, and Z gates, phase gates $S$ and $T$, and the CNOT cascade, the operations are performed strictly via address permutations and modulo-$2^b$ additions in phase. Hardware measurements across $2$ to $10$ qubits confirm exact numerical execution with $F = 1.0$ and $\mathcal{N} = 1.0$. Multi-qubit entanglement generation was verified in HW by preparing a 3-qubit GHZ state using the sequence $H_0 \to \text{CNOT}_{0\to 1} \to \text{CNOT}_{1\to 2}\ket{000}$, which likewise yielded $F = 1.0$ and $\mathcal{N} = 1.0$.

Gates that convert through the AU, described in Algorithm \ref{alg:trig_single_qubit_gates}, are not exact, and their error depends on the state they act on. Repeated applications of the Hadamard gate on the initial state $\ket{0}$, i.e., $H^d\ket{0}$ for $d = 1, \dots, 10$, cycle deterministically between $\ket{0}$ and $\ket{+}$. Both states lie on the real axis, i.e., $\text{Im}(c') = 0$, so the octagonal magnitude approximation in Equation \ref{eqn:mag_approx} incurs no bias on this orbit. In HW, the state after an even number of Hadamard gates has $F = 1.0$ and $\mathcal{N} = 0.9976$ for $d$ up to $10$, i.e., the error does not grow with depth on this orbit. The deficit of $0.9976 = \cos^2(4\pi/256)$ is a $4$-LSB radial error from the coarse top bin of the $\arccos$ LUT, as magnitudes close to unity fall into index $1023$, which stores $\theta = 4$ rather than $0$, and $\arccos$ is steep near $1$, so that one LUT step spans about $3.6$ LSBs of $\theta$. This orbit is a favourable special case, with real amplitudes, no magnitude bias and $H^2 = I$, and should not be read as a bound for general circuits.

For arbitrary rotations the error is larger. A single $R_x$ or $R_y$ rotation leaves both $F$ and $\mathcal{N}$ within $0.24\%$ of unity, and typically within $0.02\%$, while a controlled phase rotation on $\ket{11}$ gives $F = \mathcal{N} = 1.0$ for rotation angles from $\pi/8$ to $\pi$. In contrast, $R_z$ rotations on $\ket{+}$ produce off-axis amplitudes, which activate the positive bias of Equation \ref{eqn:mag_approx}. Table \ref{tab:rz_fidelity} shows that the norm is inflated by up to $24\%$ after a single $R_z$ gate, while the direction remains accurate at $F \approx 0.9998$. Errors of this kind accumulate across consecutive conversion-requiring gates, as shown for the QFT below.

\begin{table}
    \centering
    \caption{Hardware measurements after a single $R_z(\alpha)$ gate applied to $\ket{+}$, for $b=8$.}
    \label{tab:rz_fidelity}
    \begin{tabular}{ccc}
        \hline
        $\alpha$ & $\mathcal{N}$ & $F$ \\ \hline \hline
        $\pi/8$ & 1.1467 & 0.9998 \\ \hline
        $\pi/4$ & 1.2430 & 0.9998 \\ \hline
        $\pi/2$ & 1.1224 & 0.9998 \\ \hline
        $\pi$   & 1.0000 & 1.0000 \\ \hline
    \end{tabular}
\end{table}

Table \ref{tab:qft_fidelity} summarises the software fidelity, state norm, and $L_2$ error for an all-qubit QFT initialised in the state $\ket{11...1}$ for $n = 2$ to $8$ qubits. For $b=8$, the directional fidelity remains $F = 1.0$ due to cyclic phase alignment for $n \le b$, but this hides a state norm which increases up to $1.3854$ at $n=8$, corresponding to $\varepsilon_{L_2} = 0.1770$. Unlike the hardware octagonal bias, this software norm inflation is a consequence of integer floor truncation of $\arccos(|c'|)$ when packing $\theta$, combined with the basis amplitude $2^{-n/2}$ approaching the coarsest radial step size, where $\pi/2^b \approx 1.23 \times 10^{-2}$. Increasing the quantisation resolution to $b=16$ eliminates this truncation growth and preserves the norm, maintaining $\mathcal{N} = 1.0$ and $F = 1.0$ across all tested qubit counts. The $b=8$ mode is therefore only suitable for QFTs with a small number of qubits.

\begin{table}
    \centering
    \caption{Software QFT circuit directional fidelity ($F$), state norm ($\mathcal{N}$), and $L_2$ error scaling for $b=8$ and $b=16$}
    \label{tab:qft_fidelity}
    \resizebox{\textwidth}{!}{
        \begin{tabular}{ccccccc}
            \hline
            Qubits ($n$) & Gate Count & SW $F$ ($b=8$) & SW $\mathcal{N}$ ($b=8$) & $L_2$ Error ($b=8$) & SW $F$ ($b=16$) & SW $\mathcal{N}$ ($b=16$) \\
            \hline \hline
            2 &  3 & 1.0000 & 1.0142 & 0.0071 & 1.0000 & 1.0000 \\ \hline
            3 &  6 & 1.0000 & 1.0362 & 0.0179 & 1.0000 & 1.0000 \\ \hline
            4 & 10 & 1.0000 & 1.0393 & 0.0195 & 1.0000 & 1.0000 \\ \hline
            5 & 15 & 1.0000 & 1.0721 & 0.0354 & 1.0000 & 1.0000 \\ \hline
            6 & 21 & 1.0000 & 1.1592 & 0.0766 & 1.0000 & 1.0000 \\ \hline
            7 & 28 & 1.0000 & 1.2297 & 0.1089 & 1.0000 & 1.0000 \\ \hline
            8 & 36 & 1.0000 & 1.3854 & 0.1770 & 1.0000 & 1.0000 \\ \hline
        \end{tabular}
    }
\end{table}

The same QFT was then run on the accelerator for $n=2$ to $10$ and compared against a double precision QFT, giving the results in Table \ref{tab:hw_qft_fidelity}. The output phases remain largely correct, with $F$ falling gradually from $1.0$ at $n=2$ to $0.780$ at $n=10$. However, the norm grows much faster than in the software model, reaching $\mathcal{N} = 1.29$ at $n=3$ and $\mathcal{N} = 52.2$ at $n=10$. In the $n=3$ output, for instance, the magnitude of the $\ket{001}$ amplitude is $0.427$ against an exact value of $0.354$, with the correct phase. A reference QFT that drops the same rotations as the hardware, i.e., those with $d \ge 8$, gives results essentially identical to the exact QFT, so the dropped rotations are not the cause. The growth is attributed to the one-sided bias of the octagonal magnitude estimator and the truncated $\arccos$ index, which compound over the $n(n+1)/2$ gates of the QFT that require conversion, although the contribution of each has not been isolated. The hardware QFT at $b=8$ should consequently be regarded as a performance benchmark of the datapath, with correct dataflow and phases but not as a numerically reliable QFT for $n > 2$. Reducing this error, e.g., through a more accurate magnitude estimator, a finer $\arccos$ table near unity, rounding rather than truncating the table index, or periodic renormalisation, is left for future work.

\begin{table}
    \centering
    \caption{Hardware QFT on $\ket{11...1}$ for $b=8$ against a double precision QFT, showing the state norm $\mathcal{N}$ and directional fidelity $F$.}
    \label{tab:hw_qft_fidelity}
    \begin{tabular}{ccc}
        \hline
        Qubits ($n$) & HW $\mathcal{N}$ & HW $F$ \\
        \hline \hline
        2  & 1.0142 & 1.0000 \\ \hline
        3  & 1.2880 & 0.9900 \\ \hline
        4  & 2.5936 & 0.9226 \\ \hline
        5  & 4.2652 & 0.9136 \\ \hline
        6  & 7.1946 & 0.8890 \\ \hline
        7  & 11.2410 & 0.8745 \\ \hline
        8  & 18.1291 & 0.8459 \\ \hline
        9  & 29.4511 & 0.8176 \\ \hline
        10 & 52.1714 & 0.7797 \\ \hline
    \end{tabular}
\end{table}

\section{Conclusion}
\label{sec:conclusion}
To overcome the limitations of using a quantised Bloch sphere, which required the states to be separable, a quantised version of the state vector has been developed and demonstrated. While the memory requirements are significantly higher than the quantised Bloch spheres, this approach supports a universal gate set, although the accuracy of the $b=8$ representation degrades with the number of gates that require conversion to Q2.14. The hardware accelerator designed operates in conjunction with a CPU to receive instructions, to prevent re-synthesis of the programmable logic if any changes are made to the quantum circuit, and achieves a cycle reduction of $17\text{--}68\times$ for commonly used gates, and $76\text{--}87\times$ for QFT, corresponding to a $1.3\text{--}5.7\times$ wall-clock speedup over the same representation in software on an ARM core at 667\,MHz, while consuming 53\,mW of programmable-logic power. It is, however, $2\text{--}25\times$ slower than Qiskit Aer and Cirq qsim on a desktop CPU for up to $10$ qubits, which is where the full-precision state vector still fits in the cache. The benefit of the representation, an $8\times$ reduction in state memory, is expected to matter only for larger systems that were not tested. Permutation and phase gates are exact, whereas the norm of the state grows with the number of conversion-requiring gates, reaching $\mathcal{N} = 52.2$ for a $10$-qubit QFT on the hardware.

The work can be further expanded by implementing a density matrix based approach, allowing for the inclusion of noise models. It can perhaps also be extended by incorporating ideas from stabiliser-based simulators \cite{Aaronson2004}, to reduce the time complexity. Additionally, the magnitude estimator which is used in the conversion from Q2.14 to the proposed representation can be optimised further, alongside supporting $b=16$ precision modes, to reduce the errors and norm inflation incurred. Architectures using Distributed RAM on an FPGA may also be explored in the interest of further parallelisation to improve execution times.

\bibliography{bibliography.bib}
\bibliographystyle{ieeetr}

\end{document}